\documentclass[reprint,aps,prx,superscriptaddress,longbibliography]{revtex4-2}

\usepackage[colorlinks=true,citecolor=blue,urlcolor=blue,linkcolor=blue]{hyperref}
\usepackage{graphicx}
\usepackage{bm}
\usepackage{amsmath}
\usepackage{amssymb}
\usepackage{booktabs}
\usepackage[capitalise]{cleveref}
\usepackage{xcolor}

\newcommand{\dIdV}{d$I$/d$V$}
\DeclareGraphicsExtensions{.png,.jpg,.jpeg,.eps,.pdf}

\crefname{appendix}{App.}{Apps.}
\Crefname{appendix}{Appendix}{Appendices}
\crefname{section}{Sec.}{Secs.}
\Crefname{section}{Section}{Sections}
\crefname{subsection}{Sec.}{Secs.}
\Crefname{subsection}{Section}{Sections}

\begin{document}

\title{Learning Fermi surfaces from quasiparticle interference with conditional generative diffusion models}

\author{Greta Lupi}
\thanks{These authors contributed equally to this work.}
\affiliation{Department of Applied Physics, Aalto University, 02150 Espoo, Finland}
\author{Kasper Vesala}
\thanks{These authors contributed equally to this work.}
\affiliation{Department of Applied Physics, Aalto University, 02150 Espoo, Finland}
\author{Anouar Moustaj}
\thanks{These authors contributed equally to this work.}
\affiliation{Department of Applied Physics, Aalto University, 02150 Espoo, Finland}
\author{Ziying Wang}
\affiliation{Department of Applied Physics, Aalto University, 02150 Espoo, Finland}
\author{Somesh C. Ganguli}
\affiliation{Department of Physics, Nanoscience Center, University of Jyv\"askyl\"a, FI-40014 Jyv\"askyl\"a, Finland}
\author{Adolfo O. Fumega}
\affiliation{Department of Applied Physics, Aalto University, 02150 Espoo, Finland}
\author{Peter Liljeroth}
\affiliation{Department of Applied Physics, Aalto University, 02150 Espoo, Finland}
\author{Jose L. Lado}
\affiliation{Department of Applied Physics, Aalto University, 02150 Espoo, Finland}
\date{\today}

\begin{abstract}
Quasiparticle-interference (QPI) imaging is a central
strategy to probe the electronic structure of quantum materials, including weakly interacting and strongly 
correlated systems. While electronic structure
dictates the QPI, extracting a Fermi surface from a QPI map remains an open challenge, since different electronic structures can lead to similar 
QPI patterns. Here we show that generative
machine learning based on a conditional diffusion model trained by combining theoretical first-principles electronic structures and effective models
enables inferring Fermi surfaces
from experimental QPI maps. We first demonstrate the methodology in a square-lattice family of band structures, showing that our
algorithm predicts the multiple
solutions compatible with simulated QPI. 
We then demonstrate our method with experimental
measurements of 1H-NbSe$_2$, showing
that the predicted Fermi surfaces
from experimental data
follow the prediction from first-principles methods. Finally, we take a first step towards strongly correlated materials with experimental
QPI of the monolayer Mott insulator 1T-TaSe$_2$, 
and analyze the prospects of using our methodology
for learning the electronic dispersion of Hubbard bands.
Our results establish generative models trained on theoretical simulations as a promising strategy to learn Fermi surfaces from QPI measurements, 
providing a starting point for machine-learning-enabled
extraction of quasiparticle
dispersions from STM measurements.
\end{abstract}

\maketitle

\section{Introduction}

\begin{figure}[t]
    \centering
    \includegraphics[width=\linewidth]{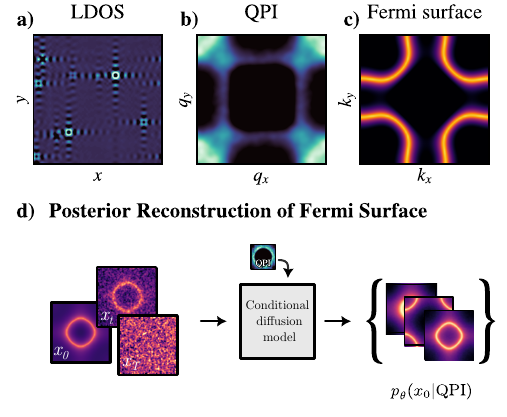}
    \caption{\textbf{QPI inversion as conditional generation.} \textbf{(a)} LDOS modulation around impurities. \textbf{(b)} QPI map, the Fourier transform of (a) with the mean removed. \textbf{(c)} Fermi surface of the pristine Hamiltonian at the same energy. \textbf{(d)} For a given QPI map, the diffusion model generates many candidate Fermi surfaces from $p_\theta(x_0\mid c)$.}
    \label{fig:fig1}
\end{figure}

Scanning tunneling microscopy and spectroscopy (STM/STS) enable probing 
the local electronic structure
with atomic resolution.
Quasiparticle interference (QPI) allows directly probing the electronic structure by relating real space oscillations
of the electronic density created by impurities to the scattering vectors
between states in the band structure~\cite{Balatsky2006,Avraham2018,Rhodes2026},
a technique widely successful in weakly interacting systems
including metals~\cite{Crommie1993,Sprunger1997,Petersen1998}, semiconductors~\cite{Kanisawa2001} and even topological insulators~\cite{Roushan2009,Zhang2009,Alpichshev2010}.
Moreover,
QPI can be measured in strongly correlated materials such as the cuprate~\cite{Hoffman2002,McElroy2003,Kohsaka2008,WangLee2003,Kreisel2015,Zeng2024}, iron-based~\cite{Sprau2017} and heavy-fermion superconductors~\cite{Allan2013}, whose electronic structure is challenging to 
properly capture with electronic structure methods. However, obtaining the electronic structure
associated with a measured QPI is not a one-to-one problem, since a scattering vector determines only the difference between two electronic momenta, and the intensity also depends on the impurity potential, the orbital character of the states, the broadening and the preprocessing of the data~\cite{Fang2013}. As a result, different electronic structures can lead to similar QPI maps, and QPI reconstruction remains a challenging inverse problem without a unique solution~\cite{Tarantola2005,Mcgreevy1988}.

Machine learning has risen as a new strategy
to extract complex information in quantum materials~\cite{Carleo2019,Carrasquilla2020,Dawid2025,Schmidt2019,Zhang2019,Bohrdt2019,Rem2019,Chen2021},
and in particular from scanning-probe experiments.
This includes faster acquisition, denoising and direct prediction of microscopic parameters~\cite{Natterer2020,Kuijf2025,Hlozny2026}, and more broadly to solve inverse problems by combining physical simulations with experiments~\cite{Raissi2018,Karniadakis2021,Lu2021}. Most supervised approaches are deterministic regressions, which return one output for each measurement, as in the case of learning the Hamiltonian of the system~\cite{Wiebe2014,Wang2017,Bairey2019,Li2020,Samarakoon2020,Anshu2021,Kokail2021,Samarakoon2022,Huang2023,Gebhart2023,Karjalainen2023,Khosravian2024,Lupi2025,Koch2025,Karjalainen2026,Nigmatulin2026,Lupi2026molecular,Lupi2026nanographene}. 
However, in certain instances, an experimental measurement
can be consistent with multiple models of Hamiltonians,
a case that represents a challenge for conventional supervised learning.
Generative machine learning, on the other hand, 
is able to directly map to a distribution of solutions, given
an experimental observation, and it has been used to design and infer quantum many-body models~\cite{Koch2022,Koch2023}. In particular, diffusion generative models learn high-dimensional distributions through a stochastic denoising process and can be conditioned on indirect observations~\cite{Ho2020,Song2021,Vincent2011,Daras2024,Chung2025}. They are now widely used for inverse problems with several solutions~\cite{Chung2023,Arruda2026}, including in the physical sciences~\cite{Jones2026,Shan2026}. A diffusion model can make many predictions for the same measurement, which allows studying the spread of the solutions in addition to their accuracy. Whether such an algorithm, trained solely on theoretical simulations, can find the electronic structure behind a measured QPI map remains an open question.

Here we demonstrate a methodology
based on conditional diffusion generative learning to 
map the electronic structure from quasiparticle
interference measurements with STM.
We train our algorithm solely on simulated pairs of QPI maps and Fermi surfaces, which we compute from effective models and from first-principles electronic structures. Our generative algorithm provides candidate Fermi surfaces for
the same QPI map simply from repeated predictions.
We first demonstrate our method on a
family of band structures in the square lattice, 
where our algorithm predicts the two Fermi surfaces compatible with each QPI map. We then apply it to two van der Waals monolayers,
a metal 1H-NbSe$_2$ and the Mott insulator 1T-TaSe$_2$. 
For the metal 1H-NbSe$_2$, we find that the predicted Fermi surfaces follow the first-principles band structure, and that they
locate the Fermi level within a region of the band. 
Finally, we take a first step towards strongly correlated materials with measured maps of the monolayer Mott insulator 1T-TaSe$_2$~\cite{Chen2020,Nakata2021,Tian2024},
analyzing the impact
of the narrow bandwidth~\cite{Dalal2025,Yuan2026} and of the self-energy in our procedure. 
The paper is organized as follows. In \cref{sec:inverse} we formulate the inversion of QPI as conditional generation with a diffusion model. In \cref{sec:ensembles} we introduce the three training ensembles and the simulation of their QPI. In \cref{sec:validation} we test the algorithm on simulated data. In \cref{sec:experiment} we apply it to measured grids of 1H-NbSe$_2$ and 1T-TaSe$_2$. In \cref{sec:discussion} we discuss the applicability
of our method and its extension to strongly correlated materials, and in \cref{sec:conclusion} we summarize our results. 

\section{QPI inversion as conditional generation}
\label{sec:inverse}

Quasiparticle interference relies on how the local
density of states changes due to the presence of impurities.
From a theoretical perspective, this can be described by starting
with the translationally invariant Green's function $G_0^{\mathrm{R}}(\mathbf{k},E)$, and deriving how the local density of states is changed. In the standard $T$-matrix description, the Fourier transform of this change is~\cite{WangLee2003,Balatsky2006,Fang2013,Avraham2018,Rhodes2026}
\begin{equation}
\begin{split}
\delta\rho(\mathbf{q},E)
\propto{}&
-\operatorname{Im}
\int_{\mathrm{BZ}} d\mathbf{k}\\
&\times\operatorname{Tr}\!\left[
G_0^{\mathrm{R}}(\mathbf{k},E)
\mathcal{T}(E)
G_0^{\mathrm{R}}(\mathbf{k}+\mathbf{q},E)
\right],
\end{split}
\label{eq:qpi}
\end{equation}
where $\mathcal{T}$ is the impurity scattering matrix and the trace runs over the internal degrees of freedom of the effective model. The spectral function
\begin{equation}
A(\mathbf{k},E)=-\frac{1}{\pi}\operatorname{Im}\operatorname{Tr}G_0^{\mathrm{R}}(\mathbf{k},E),
\end{equation}
marks the regions of momentum space that carry spectral weight at energy $E$, which form the Fermi surface at $E=E_F$ and constant-energy contours at other energies. The corresponding oscillations in real space are the Friedel oscillations around an impurity~\cite{Mahan1981ManyparticleP,Altland_Simons_2010,Taylor_Heinonen_2002}.
Equation~\eqref{eq:qpi} shows which information QPI keeps and which it loses. The signal at a given $\mathbf{q}$ sums contributions from many pairs $(\mathbf{k},\mathbf{k}+\mathbf{q})$ and depends on more than the geometry of the Fermi surface, and therefore different Fermi surfaces can give the same QPI map. Measured data add further unknowns, such as the defect structure, noise, drift and the preprocessing.

We represent the target of the algorithm by a Fermi-surface map $x_0$ and the input by a QPI map $c$. Strictly, $x_0$ is the constant-energy contour at the chosen energy, and for simplicity we call it the Fermi surface. A training ensemble defines a joint distribution $p_{\mathrm{train}}(x_0,c)$ through the physical parameters, the QPI simulation, the disorder and the preprocessing. We learn the corresponding conditional distribution with a denoising network $\epsilon_\theta$ with trainable parameters $\theta$, whose predictions follow a distribution $p_\theta$,
\begin{equation}
p_{\theta}(x_0\mid c)\approx p_{\mathrm{train}}(x_0\mid c),
\label{eq:conditional}
\end{equation}
so that repeated predictions for the same QPI map show the different solutions that the model family allows (\cref{fig:fig1}).
Since the contours at different energies differ within one band structure, a prediction of $x_0$ also identifies the energy of the cut. For a map measured at the bias $V$ this energy is $E=eV+\delta$, where $\delta$ is the shift of the chemical potential of the sample relative to the model, and therefore finding the cut is the same as finding $\delta$. The spread of the predictions at fixed $c$ reflects the ambiguity within the training ensemble. The spread gives the uncertainty of a measurement only if the simulation describes how the data were produced~\cite{Cranmer2020,Arruda2026}, a point we return to in the Discussion.

\begin{figure}[t]
    \centering
    \includegraphics[width=\linewidth]{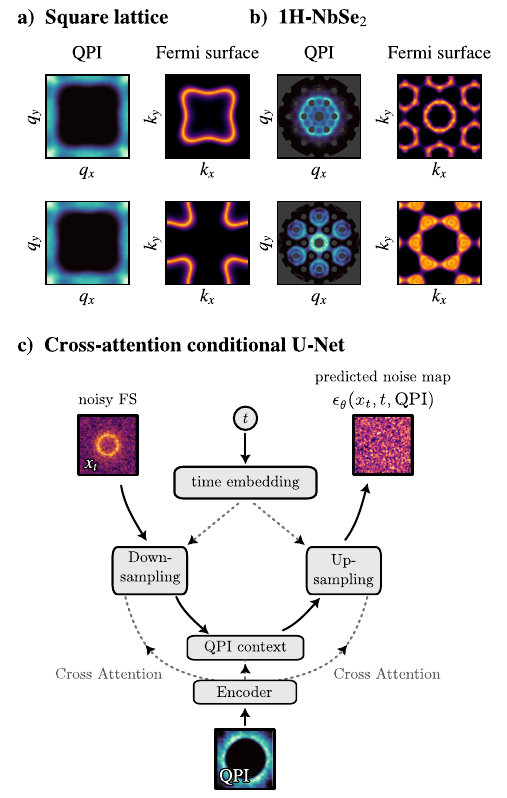}
    \caption{\textbf{Training data and network.} \textbf{(a,b)} Example QPI maps and Fermi surfaces from the square-lattice and 1H-NbSe$_2$ datasets. In (a) the two rows are a mirror pair, $(t',t'',E)$ and $(-t',-t'',-E)$, with nearly the same QPI and with Fermi surfaces shifted by $(\pi,\pi)$. In (b) the maps are seen through the tip at 3.9 and 1.8~\AA, and gray pixels are masked (\cref{app:nbse2}). \textbf{(c)} Conditional U-Net, which predicts the noise added to the Fermi surface, given the QPI.}
    \label{fig:fig2}
\end{figure}

To learn this distribution, we use a denoising diffusion probabilistic model (DDPM)~\cite{Ho2020}. In training, we corrupt the Fermi-surface map with Gaussian noise in $T$ steps,
\begin{equation}
x_t=\sqrt{\bar{\alpha}_t}\,x_0+
\sqrt{1-\bar{\alpha}_t}\,\epsilon,
\qquad \epsilon\sim\mathcal{N}(0,I),
\label{eq:diffusion}
\end{equation}
where $\bar{\alpha}_t=\prod_{s=1}^{t}(1-\beta_s)$ is given by a variance schedule $\beta_t$ (\cref{tab:arch}). The network $\epsilon_\theta$ learns to predict this noise from the noisy Fermi-surface map, the timestep and the QPI map,
\begin{equation}
\mathcal{L}_{\mathrm{noise}}=
\mathbb{E}_{(x_0,c),t,\epsilon}
\left[
\left\|\epsilon-\epsilon_\theta(x_t,t,c)\right\|_2^2
\right].
\label{eq:loss}
\end{equation}
This objective is a form of denoising score matching~\cite{Vincent2011,Song2021,Kingma2023}, and in a prediction the trained network turns pure noise step by step into a new Fermi surface consistent with the QPI map.
The denoiser is a U-Net~\cite{Ronneberger2015,DhariwalNichol2021} in which the QPI enters through cross-attention [\cref{fig:fig2}(c)], since different parts of the QPI map constrain different parts of a contour. We use the same network and training settings for the three datasets, and we give the details of the network in \cref{app:network}.

\section{Training ensembles}
\label{sec:ensembles}

The Fermi surface and the QPI map at a given energy are two views of the same constant-energy cut of the band structure. Our algorithm learns the distribution of its training ensemble, and therefore the ensemble determines what the algorithm can infer from a QPI map. Our ensembles are single-orbital and spinless tight-binding Hamiltonians, fitted to DFT calculations where needed,
\begin{equation}
\hat{H}(\boldsymbol{\lambda})=
\sum_{ij}
T_{ij}(\boldsymbol{\lambda})
\hat{c}^{\dagger}_{i}
\hat{c}_{j},
\label{eq:tase2_general}
\end{equation}
where $i,j$ label the effective sites and $\boldsymbol{\lambda}$ is the set of parameters varied across the ensemble.
The previous square lattice parametrizes
a family of band structures, where $t'$ and $t''$ change the shape of the Fermi surface. Importantly, it contains an exact degeneracy in terms of learning, 
since two Hamiltonians of the family lead to the same QPI map with different Fermi surfaces. For the two materials we take the band structure as known. The ensemble adds a small random variation to the hoppings of a reference band fitted to DFT (\cref{fig:app_models}), and for NbSe$_2$ it also varies the amplitude of the CDW. The training pairs then differ mainly by the energy of the cut, and therefore the chemical potential is the essential parameter of these training sets. The algorithm learns to place a QPI map in a given band structure. We give the settings of the ensembles and of the forward simulation in \cref{app:data}.

\subsection{Models}

We first build a controlled benchmark from the minimal model of the cuprate superconductors, where one band stemming from the CuO$_2$ planes crosses the Fermi level~\cite{Norman1995,Kreisel2015}. QPI imaging has mapped its Fermi surface and the superconducting gap in several cuprates~\cite{Hoffman2002,McElroy2003,Hanaguri2007,Kohsaka2008}. The model is a single-band tight-binding Hamiltonian on the square lattice,
\begin{equation}
\begin{split}
\hat{H}={}&-t\sum_{\langle ij\rangle}\hat{c}^{\dagger}_{i}\hat{c}_{j}
-t'\sum_{\langle\langle ij\rangle\rangle}\hat{c}^{\dagger}_{i}\hat{c}_{j}\\
&-t''\sum_{\langle\langle\langle ij\rangle\rangle\rangle}\hat{c}^{\dagger}_{i}\hat{c}_{j}
-\mu\sum_{i}\hat{c}^{\dagger}_{i}\hat{c}_{i},
\end{split}
\label{eq:cuprate_H}
\end{equation}
where the sums run over ordered pairs of first, second and third neighbors, with hopping amplitudes $t$, $t'$, $t''$ and chemical potential $\mu$.
The hoppings $t'$ and $t''$ control the shape of the Fermi surface, which changes from one cuprate family to another~\cite{Pavarini2001} and with doping~\cite{He2014,Fujita2014}, and their ranges in our family include those of these materials (\cref{app:data}). We set $t=1$ as the energy unit and generate pairs of Hamiltonians, one with random $t'$ and $t''$ of both signs and its partner with $(-t',-t'')$. Since shifting $\mu$ is the same as shifting the Fermi energy, we keep $\mu=0$ and take energies that span the band. This leads to electron- and hole-like Fermi surfaces on both sides of the van Hove Lifshitz transition~\cite{Norman1995,Hoffman2002,Zeng2024,Kreisel2015}. The dispersions $\varepsilon(\mathbf{k})$ of the two Hamiltonians of a pair obey $\varepsilon_{-t',-t''}(\mathbf{k})=-\varepsilon_{t',t''}(\mathbf{k}+(\pi,\pi))$. The QPI map of one at the energy $E$ and that of the other at $-E$ then have the same distribution, while their Fermi surfaces differ by a shift of $(\pi,\pi)$ (\cref{app:baselines}). Every QPI map of the family therefore has two compatible Fermi surfaces, and we compare a prediction with the nearer of the two. With this simple family we test whether the algorithm can predict sharp Fermi surfaces and represent the two compatible Fermi surfaces.

Our first material is monolayer 1H-NbSe$_2$, which hosts a $3\times3$ CDW. We use a single-band tight-binding model on the triangular Nb lattice with the CDW as an onsite potential,
\begin{equation}
\hat{H}=\sum_{ij}t(\mathbf{r}_i-\mathbf{r}_j)\hat{c}^{\dagger}_{i}\hat{c}_{j}+\sum_{i}V_{\mathrm{CDW}}(\mathbf{r}_i)\hat{c}^{\dagger}_{i}\hat{c}_{i},
\label{eq:nbse2}
\end{equation}
where $i,j$ run over the Nb sites at the positions $\mathbf{r}_i$, the hoppings $t$ are fitted to DFT, and $V_{\mathrm{CDW}}$ is the CDW potential with the wave vectors $\mathbf{Q}_j=\mathbf{G}_j/3$. The ensemble varies the amplitude of this potential, the hopping of each shell and the overall bandwidth (\cref{app:nbse2}). We simulate each QPI map as seen by the tip of the microscope at a random height above the Nb plane. Electrons tunnel through the vacuum with a decay that grows with their in-plane momentum, so that the tip damps the large wave vectors of the map, as we also find in a DFT calculation of the monolayer (\cref{fig:app_nbse2_tunnelling}). The chemical potential enters the ensemble only through the energy of the cut. Since the energies of the ensemble span the band, the cut that the algorithm selects for a measured map determines a rigid shift $\delta$ of the chemical potential, which can stem from charge transfer with the substrate.

The second material is monolayer 1T-TaSe$_2$ in the commensurate CDW phase, where 12 Ta atoms contract toward a central one and form a star-of-David cluster in a $\sqrt{13}\times\sqrt{13}$ supercell. These clusters form a triangular superlattice with narrow low-energy bands, whose dispersion depends on the lattice distortion, spin-orbit coupling, correlations and the dielectric environment~\cite{Chen2020,Nakata2021,Dalal2025,Yuan2026}. Monolayer 1T-TaSe$_2$ is a Mott insulator, whose gap is absent in semilocal DFT~\cite{Chen2020,Nakata2021,Tian2024}. In this monolayer, density modulations imaged with STM have given signatures of a quantum spin liquid with a spinon Fermi surface~\cite{Ruan2021}. Our model is a single-particle description without spin-orbit coupling, and its ``Fermi surfaces'' are the constant-energy contours of the DFT band, which give the single-particle reference for the many-body state of the monolayer. We include this material as a first step towards strongly correlated systems, for which the single-particle band is the starting point of a many-body description.

We use as effective model a single-orbital Wannier
tight-binding model on the triangular lattice of star-of-David clusters,
\begin{equation}
\hat{H}=\sum_{ij}t(\mathbf{r}_i-\mathbf{r}_j)\hat{c}^{\dagger}_{i}\hat{c}_{j},
\label{eq:tase2}
\end{equation}
where $i,j$ run over the clusters at the positions $\mathbf{r}_i$. Its band is 14~meV wide, and its hoppings are the Fourier transform of the isolated band at the Fermi level of our DFT calculation (\cref{app:tase2}). It keeps inversion and $C_6$ symmetry and breaks the mirror planes of the star of David, and therefore its constant-energy contours are chiral [\cref{fig:bench_tase2}(a)]. We build the ensemble as for NbSe$_2$. For both materials the widths of the random variations are a choice we make, and the result applies to bands close to the reference one (\cref{app:data}).

\subsection{QPI simulation}

For each Hamiltonian we compute the Fermi surface at the chosen energy and the LDOS around a few point impurities on a periodic lattice. We solve the impurity problem exactly with the $T$-matrix of Eq.~\eqref{eq:qpi}, and the QPI map is the Fourier amplitude of the LDOS averaged over random impurity configurations (\cref{app:qpi}).
We give the LDOS a broadening $\eta$, and the target Fermi surface is the spectral function with a smaller broadening $\eta_F$ [\cref{eq:target} in \cref{app:data}]. For NbSe$_2$ the CDW peaks are much brighter than the band QPI, and for this reason we mask them in the input of the algorithm together with the Bragg peaks. For 1T-TaSe$_2$ we take $\eta=1$~meV, close to the STM energy resolution and far below the broadening expected for the monolayer on its substrate. Therefore, the 1T-TaSe$_2$ ensemble tests the method on a narrow band in the ideal case of a small broadening. This ensemble describes the limit of a sharp band, and we return to the role of the broadening in \cref{sec:tase2_experiment}.

We separate the datasets by Hamiltonian, and we describe this separation and the noise added in training in \cref{app:splits}. We show example pairs in \cref{fig:fig2}(a,b). At the broadenings of the simulation, QPI maps at different energies are clearly different. Therefore, the QPI map determines the true contour and its energy, up to the two Fermi surfaces of a pair for the square lattice.

\begin{figure*}[t]
    \centering
    \includegraphics[width=\textwidth]{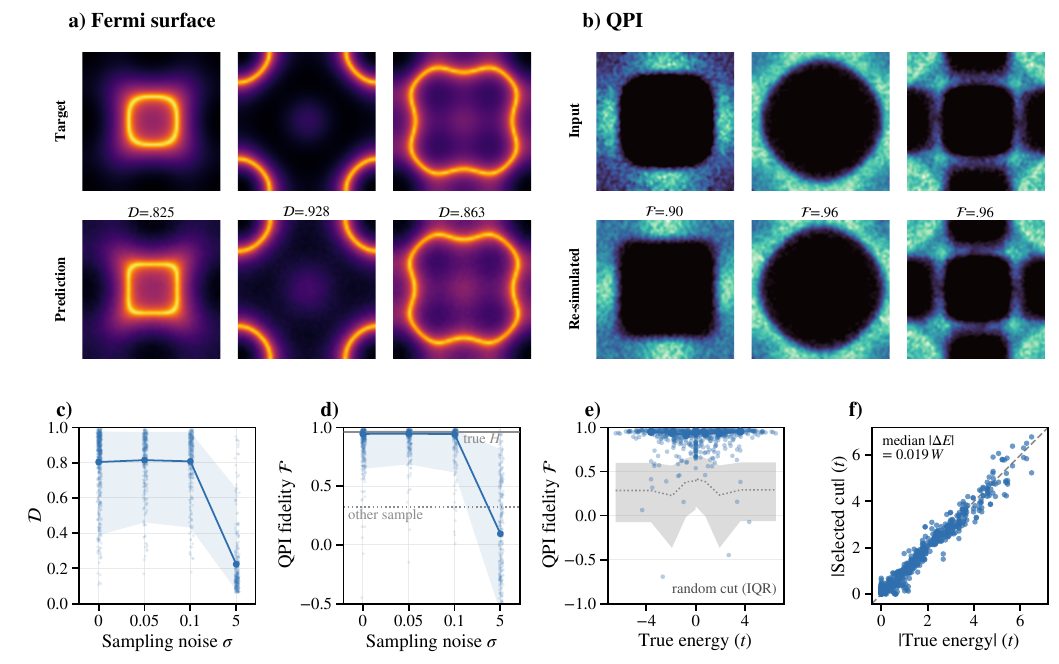}
    \caption{\textbf{Square-lattice benchmark.} \textbf{(a)} Target and predicted Fermi surfaces of three test maps, with their inverse average symmetric surface distance $\mathcal{D}$. \textbf{(b)} QPI map and QPI re-simulated from each prediction, with their QPI fidelity $\mathcal{F}$. \textbf{(c)} $\mathcal{D}$ and \textbf{(d)} $\mathcal{F}$ versus the noise $\sigma$ added to the QPI map. \textbf{(e)} $\mathcal{F}$ against the true energy of the cut, with a random cut in gray. \textbf{(f)} Absolute value of the selected cut against that of the true energy, in units of $t$. The panels are described in \cref{app:benchmark}.}
    \label{fig:bench_square}
\end{figure*}

\section{Fermi surfaces from simulated QPI}
\label{sec:validation}

For simulated maps we know the true Fermi surface and the true energy of each map, which allows a direct test of the inversion. We now address whether the algorithm finds the contour and the energy of the cut on simulated maps not used in training, also when noise is added to the QPI map (\cref{fig:bench_square,fig:bench_nbse2,fig:bench_tase2}).

\subsection{Figures of merit}

We compare the predicted and true Fermi surfaces through the inverse average symmetric surface distance (IASSD) $\mathcal{D}$, which is 1 for exact overlap and decreases with the mean distance between the two contours~\cite{Heimann2009} (\cref{app:benchmark}). Since a geometric figure of merit does not test whether the predicted Fermi surface reproduces the QPI map, we also test each prediction through its QPI fidelity. We match the prediction to the closest member of a set of model Hamiltonians and simulate the QPI of that member with new impurity configurations. The QPI fidelity $\mathcal{F}$ is the correlation coefficient between this QPI and the original QPI map~\cite{Pearson1895}, which is 1 for equal maps and close to 0 for unrelated ones. We also call fidelity $\mathcal{F}$ the correlation between any other two maps. As a reference we take a cut chosen at random, given by $\mathcal{F}$ between the QPI map and the other maps of the dataset. The energy of the matched member is the cut that the algorithm selects, and its distance $|\Delta E|$ from the true energy, in units of the bandwidth $W$, measures how well the map is placed in the band (\cref{app:forward}).

\subsection{Benchmarks on simulated data}

\begin{figure*}[t]
    \centering
    \includegraphics[width=\textwidth]{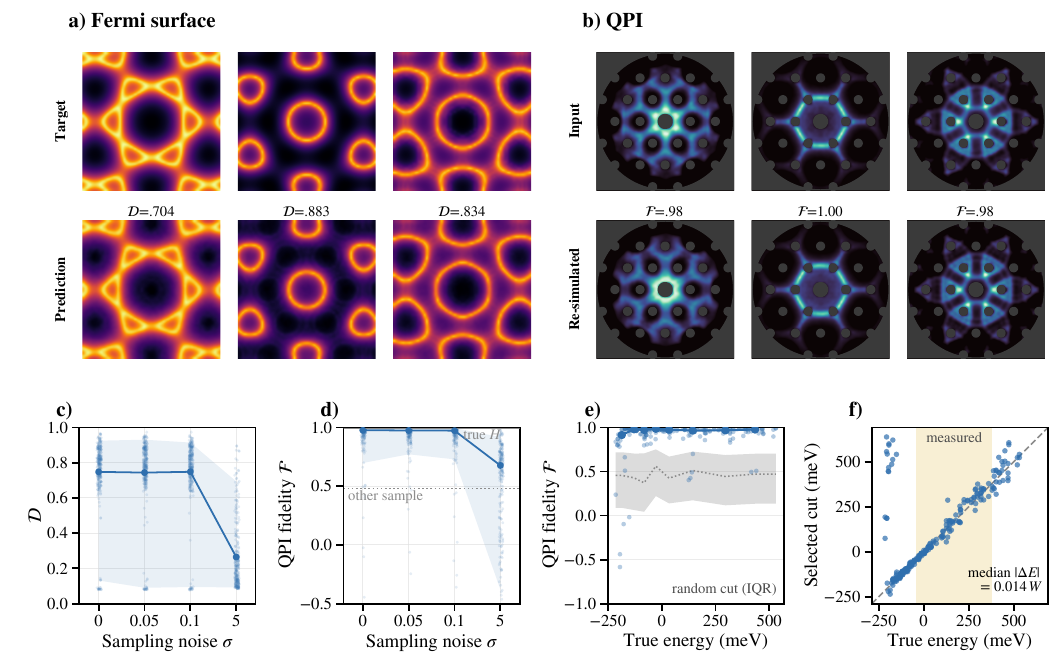}
    \caption{\textbf{1H-NbSe$_2$ benchmark.} Panels as in \cref{fig:bench_square}, with one target per map and the signed energies in (f). Gray QPI pixels are masked in the input of the algorithm and in $\mathcal{F}$ (\cref{app:nbse2}). Energies in (e,f) are measured from half filling. Each test map is seen through the tip at its own height. The shaded range in (f) is that of the measured biases (\cref{sec:experiment}).}
    \label{fig:bench_nbse2}
\end{figure*}
\begin{figure*}[t]
    \centering
    \includegraphics[width=\textwidth]{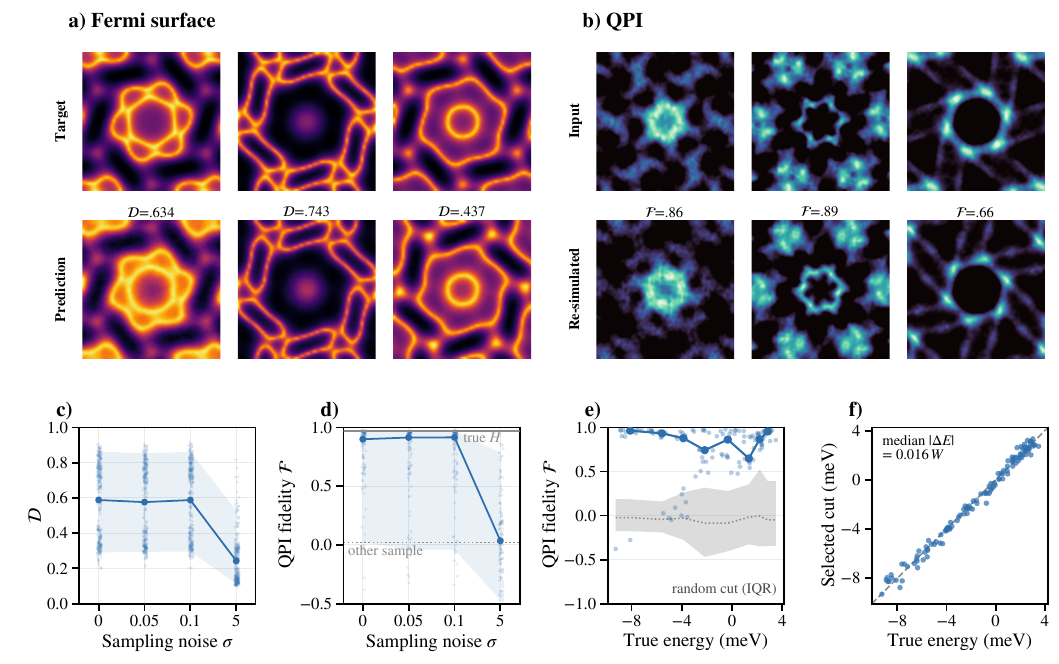}
    \caption{\textbf{1T-TaSe$_2$ benchmark} with the chiral model. Panels as in \cref{fig:bench_nbse2}. Energies in (e,f) are measured from the Fermi level of the DFT band.}
    \label{fig:bench_tase2}
\end{figure*}

We first consider the square lattice, where each QPI map has two compatible solutions (\cref{fig:bench_square}). We find a mean $\mathcal{D}$ of 0.8 with respect to the nearer one, far above the value for a random target or for the average training Fermi surface, and nearly the same over the whole band. It is unchanged for weak noise and drops when the QPI map is pure noise. The QPI fidelity is close to that of the true Hamiltonian re-simulated [solid gray line in \cref{fig:bench_square}(d)]. Since the two solutions of a map belong to opposite energies, the QPI determines the energy of the cut only in absolute value, which the algorithm finds accurately [\cref{fig:bench_square}(f)].

This degeneracy shows why a generative algorithm is needed. The predictions of the algorithm split between the two compatible Fermi surfaces, with each of them returned in about half of the predictions. In contrast, a deterministic network trained on the same data with a pixel-wise loss returns the average of the two Fermi surfaces, which is not a Fermi surface of the model (\cref{app:baselines}).

We now turn to the two materials, where the band structure is known and the task is to find the cut, starting with NbSe$_2$ (\cref{fig:bench_nbse2}). The IASSD is again far above the random references, robust to weak noise and best in the middle of the band, and the QPI fidelity is close to that of the true Hamiltonian. Note that the tip imposes a similar radial envelope on all maps, which raises the QPI fidelity also between unrelated maps. With this envelope subtracted, $\mathcal{F}$ between unrelated maps vanishes, whereas the predictions keep a high $\mathcal{F}$ (\cref{app:forward}). The selected cut follows the true energy closely [\cref{fig:bench_nbse2}(f)]. The exceptions are a few maps at the bottom of the band, which the algorithm reads as the top of the band. Through the tip, the QPI of the electron pockets at the bottom and that of the hole pocket at the top are both dominated by a small ring around $\mathbf{q}=0$. All these maps are below the range of the measured biases.

To test whether the cut is also found in a narrow band, we finally consider 1T-TaSe$_2$ in the ideal case of a small broadening (\cref{fig:bench_tase2}). Even for this narrow band, we find that the predicted Fermi surfaces and the QPI fidelity remain far above the random references. They are less accurate than for the other two systems, and the QPI fidelity is further below that of the true Hamiltonian. We find the selected cut with the same precision in units of the bandwidth as for NbSe$_2$, which in this band is a fraction of a meV.

For the two materials the algorithm thus finds the cut of the band to within about 1.5\% of the bandwidth (\cref{app:forward}). With two controls on the square lattice we show that the algorithm uses the QPI in addition to what it learned from the training set (\cref{app:controls}). Without the QPI the IASSD and the QPI fidelity drop close to the random references, and given the QPI of a different Hamiltonian the algorithm reproduces that QPI map as well as it does with the matched one.
Repeated predictions also provide information that a single prediction does not contain. For a fixed QPI map a narrow spread of the predictions means that the training ensemble constrains the solution well, whereas a broad spread, or predictions that split into distinct Fermi surfaces, mark a degenerate inverse problem. The square lattice is an example of this case, where the predictions split between the two compatible Fermi surfaces. The spread can be read in this way only when the predictions are also accurate, since a poorly trained algorithm returns varied predictions as well. We have not tested whether the width of the spread gives the real uncertainty.

\section{Fermi surfaces from measured QPI}
\label{sec:experiment}

A measured QPI map reflects the real defects and the noise of the experiment, which our simulations capture at the level of an effective model. The simulated data show that the algorithm finds the Fermi surface and the cut of the band.
In the following we focus on the ability of the algorithm
to predict the band structure cuts directly from
experimentally measured QPI maps.
This is the central test of the method, since the algorithm is trained solely on theoretical simulations and has not seen any measured map.

\subsection{\texorpdfstring{Measured 1H-NbSe$_2$}{Measured 1H-NbSe2}}

We first apply the algorithm trained on NbSe$_2$ to a spectroscopic grid of monolayer 1H-NbSe$_2$ on highly oriented pyrolytic graphite (HOPG).
After the Fourier transform of each \dIdV{} map, a drift correction and the same masking as in training, we obtain 15 QPI maps between $-40$ and 380~mV. The measured maps are outside the simulated ensemble (\cref{app:experiment}), and therefore the inference is an extrapolation. We use the QPI fidelity to see where the predictions still reproduce the measurement.

\begin{figure*}[t]
    \centering
    \includegraphics[width=\textwidth]{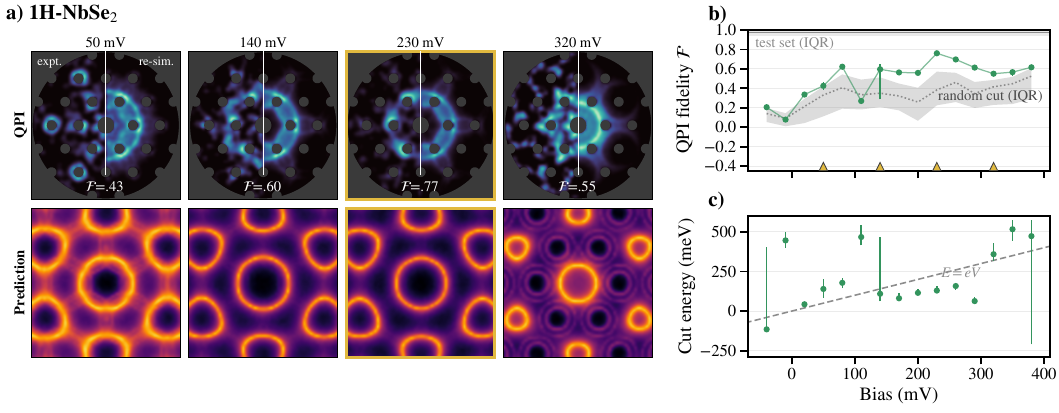}
    \caption{\textbf{Experimental inference for 1H-NbSe$_2$.} \textbf{(a)} Measured QPI (left half) and QPI re-simulated from the predicted Fermi surface through the tip (right half) at four biases, with the predicted Fermi surfaces below. \textbf{(b)} QPI fidelity $\mathcal{F}$ versus bias, with the simulated test set (upper gray band) and a random cut (lower gray band) as references. \textbf{(c)} Energy of the selected cut versus bias. The distance from the dashed line $E=eV$ is the shift $\delta$. Details in \cref{app:experiment}.}
    \label{fig:experiment}
\end{figure*}

We find that the predicted Fermi surfaces follow the first-principles band structure (\cref{fig:experiment}).
At 13 of the 15 biases $\mathcal{F}$ is above the interquartile range of the random cuts [\cref{fig:experiment}(a,b)], and at several of them it comes close to that of the best simulated map of the dataset. At $-10$ and 110~mV it is below the median of the random cuts.
The measured maps are also in agreement with our DFT calculation of the tunneling. Between 20 and 80~mV they show no feature from the scattering between the pockets at $\Gamma$ and K, since the tip sees mostly the pocket at $\Gamma$ (\cref{app:nbse2,app:experiment}).
At several biases the measured maps also show small rings around the CDW wave vectors, which the re-simulated maps lack, since the rings are tails of the masked CDW peaks [\cref{fig:experiment}(a)].

To locate the measured maps in the band, we now consider the cut that the algorithm selects [\cref{fig:experiment}(c)]. From 20 to 290~mV the selected cut remains in the same part of the band, roughly 40 to 180~meV above half filling, except at 110~mV, where the QPI fidelity is low. At the highest biases it moves to the upper part of the band. We find that the selected cut changes little with the bias, and therefore the maps constrain $\delta$ to a region of the band. A direct comparison of the measured maps with QPI simulated for the reference band points to the same part of the band, with a QPI fidelity that changes little over 150~meV (\cref{app:experiment}). As a result, the measured maps locate the Fermi level within a region of the band of roughly 150~meV.

\begin{figure*}[t]
\includegraphics[width=\textwidth]{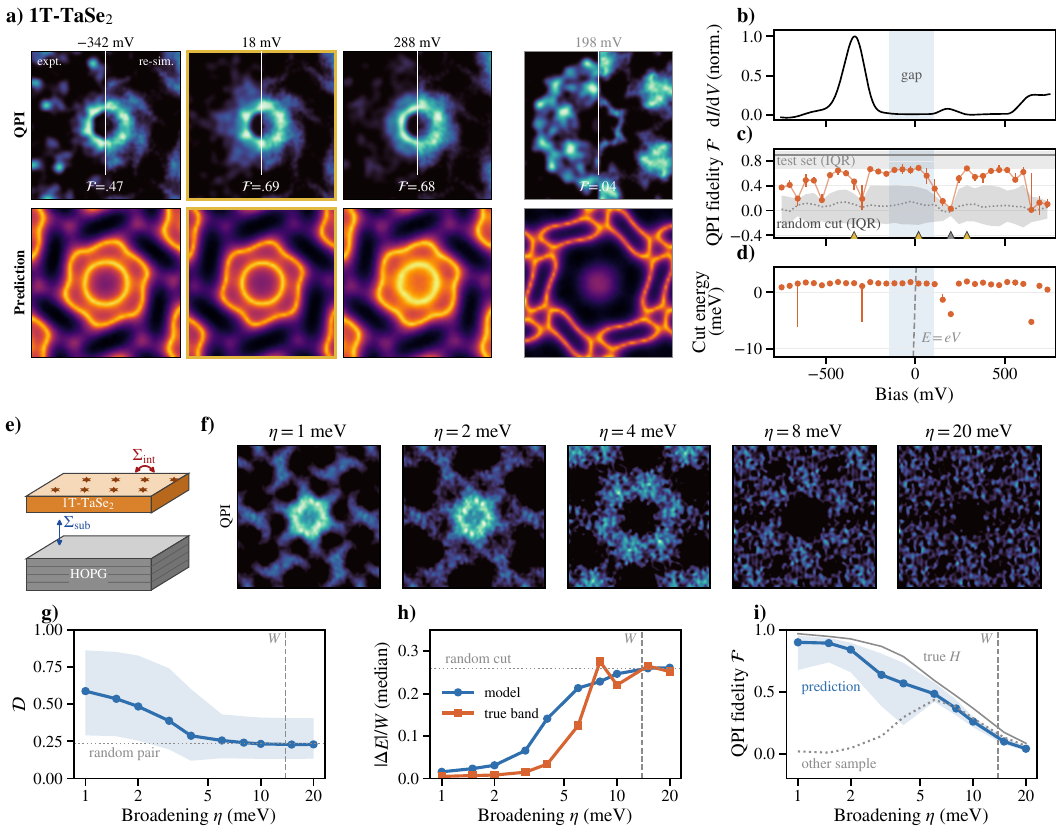}
\caption{\label{fig:app_tase2_experiment}\textbf{Measured monolayer 1T-TaSe$_2$ and the role of the self-energy.} \textbf{(a)} Measured (left) and re-simulated (right) QPI with the predicted Fermi surfaces at four biases. With the single-particle training data the QPI fidelity \textbf{(c)} is high also inside the gap of the measured spectrum \textbf{(b)}, and the selected cut \textbf{(d)} does not follow the bias. \textbf{(e)} In the monolayer on HOPG the self-energy stems from the interactions within the star-of-David clusters, $\Sigma_{\mathrm{int}}$, and from the coupling to the substrate, $\Sigma_{\mathrm{sub}}$. Its imaginary part broadens the QPI \textbf{(f)}. As the broadening $\eta$ increases, the predicted Fermi surface \textbf{(g)} and the selected cut \textbf{(h)} lose their accuracy and the QPI fidelity \textbf{(i)} drops, for the algorithm trained at $\eta=1$~meV and in (h) also for the true band. Details in \cref{app:tase2_experiment}.}
\end{figure*}

\subsection{\texorpdfstring{Towards strongly correlated materials with 1T-TaSe$_2$}{Towards strongly correlated materials with 1T-TaSe2}}
\label{sec:tase2_experiment}

As a first step towards strongly correlated materials, we now apply the algorithm trained on 1T-TaSe$_2$ to a spectroscopic grid of the monolayer (\cref{fig:app_tase2_experiment}). We find a QPI fidelity as high as for NbSe$_2$ [\cref{fig:app_tase2_experiment}(a,c)]. Surprisingly, however,
the selected cut is the same at all biases, and the agreement is as good inside the gap of the measured spectrum as outside it [\cref{fig:app_tase2_experiment}(b,d)]. This result stems primarily from a bright ring at small $q$ that is present at all biases, whereas the shape of the contour is not reproduced (\cref{app:tase2_experiment}). Importantly, the comparison with the measured spectrum shows when the training data miss the physics of the sample, despite
an apparent high fidelity.

This behavior above emphasizes that learning the measured monolayer requires
carefully accounting for the peculiarities of the system, namely narrow bands, strong correlations and substrate coupling comparable to the bandwidth. The measured spectrum has a gap at the Fermi level, with spectral weight on each side that we attribute to the Hubbard bands of the star-of-David band~\cite{Chen2020,Nakata2021}. In contrast, our single-particle model features a single band that would emulate one of the Hubbard bands, 
yet without their interaction-induced finite-lifetime. 
It is important to note that this band is narrower than the broadening of the measured states (\cref{app:tase2_experiment}). This broadening stems from the imaginary part of their self-energy, which includes both the electronic interactions and the coupling to the substrate.

We now analyze the prospects of learning the dispersion of the Hubbard bands with our methodology. In Eq.~\eqref{eq:qpi} we would replace the pristine Green's function by $G_0^{\mathrm{R}}(\mathbf{k},E)=[E-\varepsilon(\mathbf{k})-\Sigma(\mathbf{k},E)]^{-1}$, which also enters $\mathcal{T}$, neglecting vertex corrections. In this system the self-energy $\Sigma=\Sigma_{\mathrm{int}}+\Sigma_{\mathrm{sub}}$ has two contributions, from the electronic interactions and from the coupling to the substrate [\cref{fig:app_tase2_experiment}(e)]. The interacting part splits the star-of-David band into the Hubbard bands, whereas the imaginary part of both terms broadens them. To see how this broadening limits the inference, we simulate the test maps of 1T-TaSe$_2$ again at larger broadenings $\eta$, keeping the Hamiltonian, the energy and the impurities of each map [\cref{fig:app_tase2_experiment}(f) to (i)]. For a broadening small compared with the bandwidth the algorithm finds the contour and the cut. As $\eta$ increases, the QPI pattern is smeared out, and from about half the bandwidth even QPI simulated with the true band no longer determines the energy of the cut [\cref{fig:app_tase2_experiment}(f,h)]. In this regime the QPI fidelity loses its discriminating power [\cref{fig:app_tase2_experiment}(i)], and the selected cut is nearly the same for all maps, as for the measured grid. Therefore, without the self-energy the algorithm would learn the band of 1T-TaSe$_2$, whereas the self-energy of the measured states erases the information on the cut from the QPI maps. Including in the training set the self-energy of the star-of-David band computed from theory would potentially enable learning the dispersion of the Hubbard bands from measured QPI, as long as their broadening remains below their dispersion. As a result, a weaker coupling to the substrate, which decreases the imaginary part of the self-energy, would favor this inference.

\section{Discussion}
\label{sec:discussion}

In a monolayer the Fermi level depends on the substrate and on doping, and QPI probes where it is located in a known band structure. 
Our manuscript treats this inversion as conditional generation, which matters whenever several contours are compatible with the same QPI map. A conditional diffusion model represents the distribution of solutions in the training ensemble and shows whether the inverse map is narrow, broad or split into distinct Fermi surfaces. Its predictions are as physical as the simulated pairs used for training, and therefore every improvement of the simulation directly improves the inference. If the experiment contains scattering channels, correlations, orbital matrix elements or preprocessing artifacts that our QPI simulation lacks, the predictions can be wrong even when they agree with each other. Therefore, simulation-based inference needs validation both on the Fermi surface and on the QPI map~\cite{Cranmer2020,Arruda2026}.

Our two measured materials show what the QPI fidelity can establish. For NbSe$_2$ it shows at which biases the predictions reproduce the measurement, whereas for the Mott insulator 1T-TaSe$_2$~\cite{Chen2020,Nakata2021,Tian2024}
narrow-band physics dominates and does not allow us to extract the dispersion
from the measured maps. 
It is worth noting that the accuracy
of predictions depends on whether
the model used to simulate the QPI describes the physics of the measured system. Our method can be extended in several directions. Varying the broadening, the impurity density and range and the preprocessing in the ensembles would account for these sources of uncertainty. Conditioning on QPI maps at several energies would make the predictions at different biases consistent with each other, and guidance during generation could push the predictions toward Fermi surfaces whose simulated QPI matches the observation~\cite{Chung2023,Daras2024,Shan2026}.

A long-term objective of our methodology would be to learn the Fermi surfaces of strongly correlated materials, where the band structure is not known beforehand. With the square lattice we showed that the algorithm can learn the shape of the Fermi surface in a family of band structures, which is the task required in this case. An ensemble that varies the hoppings of a lattice over a wide range would cover a class of materials with one trained algorithm, and the QPI would then select the band structure as well as the cut. For the cuprates, the square-lattice dispersion would have to be combined with the superconducting state, whose Bogoliubov quasiparticles dominate the measured QPI~\cite{Hoffman2002,WangLee2003,Zeng2024}. For Mott insulators such as monolayer 1T-TaSe$_2$, the training data would have to include the self-energy of the Hubbard bands from quantum many-body calculations (\cref{sec:tase2_experiment}). Since our methodology requires only simulated pairs of QPI maps and spectral functions, it can be extended to such many-body ensembles, which opens the way to learning the electronic structure of strongly correlated materials directly from QPI measurements.

\section{Conclusion}
\label{sec:conclusion}

To summarize, we have demonstrated that a conditional diffusion model, trained solely on QPI simulations of effective models and of first-principles electronic structures, allows inferring the Fermi surfaces of experimental QPI maps. 
Due to the generative nature of our algorithm, we obtain the set of candidate Fermi surfaces 
compatible with a certain QPI map. In a square-lattice family of band structures we showed that our algorithm learns the shape of the Fermi surface and predicts the two solutions compatible with each map. 
Afterwards, we moved to combine training in simulation with direct application to experimental
data. On simulated data of 1H-NbSe$_2$ and 1T-TaSe$_2$ we found the Fermi surface of each map and placed it in the band within a small fraction of the bandwidth. For measured maps of 1H-NbSe$_2$, we showed that the predicted Fermi surfaces follow the first-principles band structure, and that they correctly
locate the cut of the Fermi surface. 
Finally, we took a first step towards strongly correlated materials
with measured maps of the monolayer Mott insulator 1T-TaSe$_2$. We showed that training data with the self-energy computed from theory would allow learning the dispersion of the Hubbard bands, as long as their broadening remains below their dispersion, while in the available experimental maps the broadening exceeds the dispersion. Our results establish generative diffusion models trained on theory as a promising platform to infer the electronic structure of quantum materials from QPI, and a starting point to extract quasiparticle dispersions from STM measurements with machine learning.

\begin{acknowledgments}
We acknowledge the computational resources provided by the Aalto Science-IT project and financial support from InstituteQ, the Research Council of Finland (projects No. 370912 and 371757), the Finnish Ministry of Education and Culture through the Quantum Doctoral Education Pilot Program (QDOC VN/3137/2024-OKM-4), the Finnish Quantum Flagship (project No. 358877, Aalto University), the Finnish Centre of Excellence in Quantum Materials (No. 374166), the Research Council of Finland Academy Research Fellowship (No. 380706), the EU Horizon Europe Marie Sk{\l}odowska-Curie Actions (No. 101154353), the ERC Advanced Grant GETREAL (Grant Agreement No. 101142364) and the ERC Consolidator Grant ULTRATWISTROICS (Grant Agreement No. 101170477). We thank Luigi Camerano for useful discussions. 
\end{acknowledgments}

\section*{Data availability}
The source code and datasets used in this work are publicly available in the repositories cited in Refs.~\cite{code,datasets}.

\section*{Use of AI tools}
We used Claude Code (Anthropic), with Opus 5.5 and Fable 5.2 models, for code debugging, optimization, and proofreading.

\appendix

\section{Training datasets}
\label[appendix]{app:data}

\begin{figure}[t]
\includegraphics[width=\linewidth]{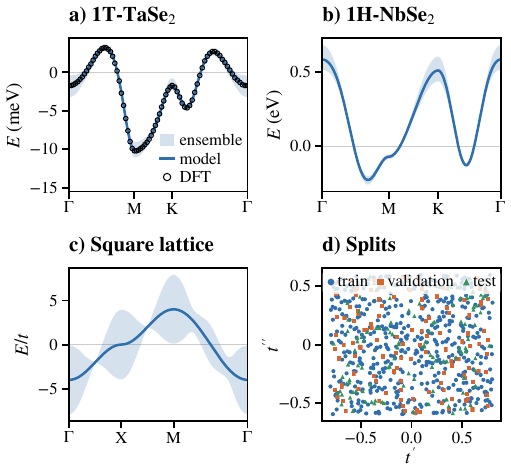}
\caption{\label{fig:app_models}\textbf{Model ensembles.} \textbf{(a)} 1T-TaSe$_2$ band from DFT (circles) and the chiral model (line), with the 5th to 95th percentile range of the 90 Hamiltonians of the ensemble (shading). \textbf{(b)} 1H-NbSe$_2$ band without CDW, measured from half filling, with the same range. \textbf{(c)} Square-lattice band at $t'=t''=0$, the center of the range of the ensemble, with the range of its 720 Hamiltonians. \textbf{(d)} Square-lattice Hamiltonians in the $(t',t'')$ plane by set.}
\end{figure}

In each dataset we pair a QPI map with the Fermi surface of the same Hamiltonian at the same energy. We list the sizes, the impurities and the broadenings in \cref{tab:datasets}. In \cref{fig:app_models} we show the three ensembles, with a reference band per system and the spread of their Hamiltonians. For the square lattice, it also shows the values of $(t',t'')$ and their separation into training, validation and test sets.
The datasets and the code used to compute all the numbers of these appendices are available in the code repository~\cite{code}.

As target we take the spectral function with a Lorentzian broadening $\eta_F$,
\begin{equation}
x_0(\mathbf{k})=-\frac{1}{\pi}\operatorname{Im}\operatorname{Tr}\left[E+i\eta_F-H(\mathbf{k})\right]^{-1},
\label{eq:target}
\end{equation}
where $H(\mathbf{k})$ is the Bloch Hamiltonian and the trace runs over its internal degrees of freedom. For a single band $H(\mathbf{k})=\varepsilon(\mathbf{k})$, and $x_0$ is a Lorentzian of half width $\eta_F$ around the contour $\varepsilon(\mathbf{k})=E$. For NbSe$_2$ in the presence of the CDW, we take the spectral function unfolded to the primitive Brillouin zone, which reduces to the single-band form without CDW. With the broadening $\eta$ of the LDOS we account for the effects that blur a measurement, namely the finite lifetime and the energy resolution. The target is the contour that we want to recover, and we give it a smaller broadening $\eta_F$, about as sharp as the $64\times64$ image allows.

\begin{table*}[t]
\caption{\label{tab:datasets}Parameters of the three training datasets not given in the text of \cref{app:data}. $W$ is the bandwidth of each Hamiltonian. The measured QPI maps are described in \cref{app:experiment}.}
\begin{ruledtabular}
\begin{tabular}{p{0.19\textwidth}p{0.24\textwidth}p{0.26\textwidth}p{0.24\textwidth}}
 & Square lattice & 1H-NbSe$_2$ & 1T-TaSe$_2$ \\
\hline
Hamiltonians (train/val./test) & 720 in 360 pairs (480/120/120) & 90 (60/15/15) & 90 (60/15/15) \\
Energies per Hamiltonian & 5 & 8, spread evenly in filling between 0.04 and 0.96 & 8, spread evenly in filling between 0.04 and 0.96 \\
Pairs (train/val./test) & 3600 (2400/600/600) & 720 (480/120/120), two maps each & 720 (480/120/120) \\
Impurities & 10, $V\sim\mathcal N(0,(2t)^2)$ & 10, $|V|\sim\mathcal U(0.21,0.50)\,W$, random sign & 10, $|V|\sim\mathcal U(3,7)$~meV, random sign \\
LDOS broadening $\eta$ & $0.07\,W$ & 20~meV & 1~meV \\
Fermi-surface broadening $\eta_F$ & $\mathcal U(0.0114,0.0229)\,W$ & $\mathcal U(0.0114,0.0229)\,W$ & $\mathcal U(0.16,0.32)$~meV \\
\end{tabular}
\end{ruledtabular}
\end{table*}

\subsection{Square lattice}

We generate 360 values of $(t',t'')$ uniformly from $-0.8<t'<0.8$ and $-0.6<t''<0.6$ and add to each Hamiltonian its partner with $(-t',-t'')$ [\cref{fig:app_models}(d)]. For the first Hamiltonian of a pair, we split the energy range between the fillings 4\% and 96\% into four equal parts and take one energy in each part, with a common random offset. We take $E=0$ as the fifth energy. For the partner we take the opposite energies and the same $\eta_F/W$. As a result, the partner at $-E$ has the Fermi surface of the first Hamiltonian at $E$ shifted by $(\pi,\pi)$ and a QPI map with the same distribution (\cref{app:baselines}). We generate the impurity configurations of the two Hamiltonians independently, and for the 60 test pairs the QPI maps of the two partners correlate at a median of $\mathcal{F}=0.96$. We compute the target, \cref{eq:target}, with the Hamiltonian of \cref{eq:cuprate_H} on the full Brillouin zone.

\subsection{\texorpdfstring{1H-NbSe$_2$}{1H-NbSe2}}
\label[appendix]{app:nbse2}

We describe the NbSe$_2$ band with a single-band tight-binding model on the triangular Nb lattice, with hoppings in 5 shells [\cref{fig:app_models}(b)]. We write its Hamiltonian in \cref{eq:nbse2}. Without CDW the dispersion is $\varepsilon(\mathbf{k})=\sum_{\mathbf{R}}t(\mathbf{R})e^{i\mathbf{k}\cdot\mathbf{R}}$, with hoppings of 21.3, 84.6, 5, $-9.1$ and $-5.7$~meV for the shells 1 to 5. We fit them to the DFT band of monolayer 1H-NbSe$_2$, and they are available in pyqula~\cite{pyqula}. 
We include the CDW as a potential $V_{\mathrm{CDW}}(\mathbf{r})\propto\sum_{j=1}^{3}\cos[\mathbf{Q}_j\cdot(\mathbf{r}-\mathbf{r}_c)]$ on the $3\times3$ supercell, where $\mathbf{Q}_j=\mathbf{G}_j/3$ and $\mathbf{r}_c$ is a hollow site. We measure energies from half filling. In the ensemble we vary the CDW amplitude, the hopping of each shell and the overall bandwidth. We first generate the peak-to-peak amplitude of the CDW potential uniformly between 0 and 200~meV. 
This range includes a weak CDW such as the one of the monolayer~\cite{Calandra2009,Lian2018}, which opens a gap of about 4~meV at the Fermi level~\cite{Ugeda2016} and barely changes the DFT Fermi surface~\cite{SilvaGuillen2016}, as well as much stronger CDWs. This range also covers the enhancement of the CDW in the monolayer~\cite{Xi2015} and its reduction by the substrate~\cite{Dreher2021}. We then multiply the hopping of each shell by a random factor, taken from a normal distribution centered at 1 with a standard deviation of 8\%, and the whole band by a common factor with a standard deviation of 4\%. The factors are restricted to the range 0.8 to 1.2, and these variations preserve all the symmetries of the model. As target we take the spectral function of the CDW model unfolded to the primitive zone. The QPI image we use covers $|q_x|,|q_y|\le0.9\,|\mathbf{G}|$ and the Fermi-surface image $|k_x|,|k_y|\le0.6\,|\mathbf{G}|$, which contains the first Brillouin zone, where $\mathbf{G}$ is a primitive reciprocal-lattice vector. We find that the CDW peaks of the QPI are up to 40 times brighter than the QPI of the band, and therefore the unmasked maps of one Hamiltonian at different energies correlate at $\mathcal{F}=0.96$. In the input of the algorithm we replace the pixels within $0.06|\mathbf{G}|$ of the $3\times3$ superlattice points and those outside $0.1<|\mathbf{q}|/|\mathbf{G}|<0.9$ by the median of the remaining pixels, which lowers it to $\mathcal{F}=0.3$.

{The NbSe$_2$ QPI maps include the effect of the tip. A Bloch component with in-plane momentum $\mathbf{p}$ decays into the vacuum as $e^{-\kappa(\mathbf{p})z}$ with $\kappa(\mathbf{p})^2=\kappa_0^2+|\mathbf{p}|^2$, where $\kappa_0$ is determined by a barrier of 4.5~eV. As a result, a tip at the height $z$ above the Nb plane probes the Green's function of \cref{app:qpi} with each component damped by $e^{-[\kappa(\mathbf{p})-\kappa_0]z}$ on both legs that reach it. The $T$-matrix is unchanged, since the impurities are located in the Nb plane. We evaluate this signal on a grid twice as fine as the Nb lattice, so that each component $\mathbf{k}+\mathbf{G}$ decays according to its momentum $|\mathbf{k}+\mathbf{G}|$ and the QPI weakens beyond the first Brillouin zone. The height $z$ is an effective height, which also accounts for the orbital form factors and the other effects that weaken large in-plane momenta. For each Hamiltonian we compute two maps at independent heights $z\sim\mathcal{U}(0,6)$~\AA, with different impurity configurations. The targets are the Fermi surfaces of the band, computed from the Hamiltonian alone. We find that the two maps of one Hamiltonian correlate at a median of $\mathcal{F}=0.9$.}

\begin{figure}[t]
\includegraphics[width=\linewidth]{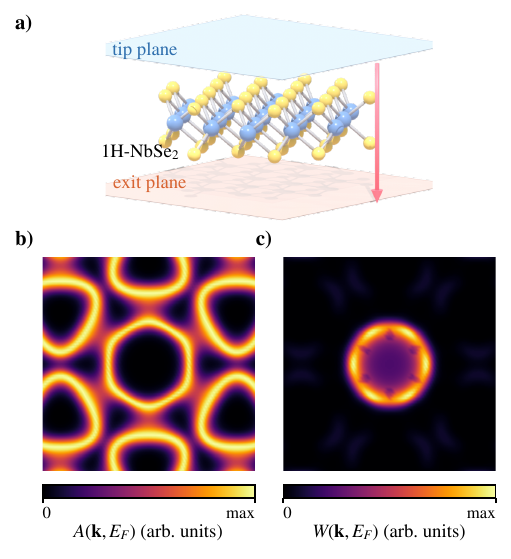}
\caption{\label{fig:app_nbse2_tunnelling}\textbf{Fermi surface of monolayer 1H-NbSe$_2$ seen by the tip, from DFT.} \textbf{(a)} Planar junction, with the tip plane above the layer and the exit plane below it. Nb atoms are blue and Se atoms yellow. \textbf{(b)} Momentum-resolved spectral function $A(\mathbf{k},E_F)$, the Fermi surface without the tip. \textbf{(c)} Momentum-resolved transmission $W(\mathbf{k},E_F)$ of \cref{eq:tunnelling_weight}. Each map is normalized to its maximum.}
\end{figure}

We can see the damping of large momenta by the tip in a DFT calculation of the monolayer (\cref{fig:app_nbse2_tunnelling}). We use a modified version of the all-electron code Elk~\cite{elk}, available through elkpy~\cite{elkpy}, which computes the momentum-resolved transmission of a planar junction [\cref{fig:app_nbse2_tunnelling}(a)]. We take the 1H layer of the bulk structure in a cell of 18~\AA, with the PBE functional~\cite{PBE} and without spin polarization. A planar tip at the height $z_t$ above the layer and an exit plane below it conserve the in-plane momentum, and therefore the transmission $T(E)=\int_{\mathrm{tip}}d^2r\int_{\mathrm{exit}}d^2r'\,|G(\mathbf{r},\mathbf{r}';E)|^2$ becomes a sum over $\mathbf{k}$ of the momentum-resolved transmission
\begin{equation}
W(\mathbf{k},E)=\sum_{nm}g_{n\mathbf{k}}\,g_{m\mathbf{k}}\,G^{\mathrm{t}}_{mn}(\mathbf{k})\,G^{\mathrm{e}}_{nm}(\mathbf{k}),
\label{eq:tunnelling_weight}
\end{equation}
where $g_{n\mathbf{k}}^2=\delta_\eta(E-\varepsilon_{n\mathbf{k}})$ selects the Bloch states $\psi_{n\mathbf{k}}$ at the energy $E$ with a broadening $\eta$, and $G^{\mathrm{t}}_{nm}(\mathbf{k})=\int_{\mathrm{tip}}\psi^*_{n\mathbf{k}}\psi_{m\mathbf{k}}\,d^2r$ and $G^{\mathrm{e}}_{nm}(\mathbf{k})$ are the overlaps of the states on the tip plane and on the exit plane. When both overlaps are replaced by the identity, we obtain the momentum-resolved spectral function $A(\mathbf{k},E)=\sum_n\delta_\eta(E-\varepsilon_{n\mathbf{k}})$, which at $E=E_F$ is the Fermi surface without the tip. We evaluate both on a $54\times54$ $k$-mesh with the two planes 3.5~\AA\ from the outer Se layers, and we show them in \cref{fig:app_nbse2_tunnelling} over the window $|k_x|,|k_y|\le0.6\,|\mathbf{G}|$ of the Fermi surfaces of \cref{fig:bench_nbse2}. Without the tip, the Fermi surface has a hole pocket at $\Gamma$ and pockets at K and K$'$ [\cref{fig:app_nbse2_tunnelling}(b)], and the K pockets account for about 70\% of the spectral weight at the Fermi level. In contrast, we find that they account for 8\% of the transmission [\cref{fig:app_nbse2_tunnelling}(c)], since the states with a large in-plane momentum decay faster into the vacuum. As a result, the tip mostly probes the pocket at $\Gamma$, which is the effect captured by our tip model. The input files and the results of this calculation are available in the code repository~\cite{code}.

\subsection{\texorpdfstring{1T-TaSe$_2$}{1T-TaSe2}}
\label[appendix]{app:tase2}

The TaSe$_2$ model is defined on the triangular lattice formed by the star-of-David clusters, with a lattice constant $a=12.65$~\AA. We write its Hamiltonian in \cref{eq:tase2}, with the dispersion $\varepsilon(\mathbf{k})=\sum_{\mathbf{R}}t(\mathbf{R})e^{i\mathbf{k}\cdot\mathbf{R}}$. We obtain the hoppings from our DFT calculation with Quantum ESPRESSO~7.2~\cite{Giannozzi2009,Giannozzi2017}, the PBE functional~\cite{PBE} and scalar-relativistic ultrasoft pseudopotentials of pslibrary~1.0.0~\cite{DalCorso2014}, without spin-orbit coupling and with cutoffs of 50 and 400~Ry. We use a $\sqrt{13}\times\sqrt{13}$ cell with 39 atoms and a height of 20~\AA. We relax it on a $3\times3\times1$ $k$-mesh until the forces are below $10^{-3}$~Ry/bohr, and we compute the band on a $12\times12\times1$ mesh with a Marzari--Vanderbilt smearing of 1~mRy. Since the DFT band at the Fermi level is isolated from the other bands, we obtain $t(\mathbf{R})$ directly as its discrete Fourier transform on the $12\times12$ $k$-mesh. We represent each of the 144 inequivalent lattice vectors $\mathbf{R}$ of the $12\times12$ supercell by its shortest equivalent vectors, which share the same hopping. In this way we obtain 156 hoppings in 18 shells and a band that spans $-10.2$ to $3.4$~meV. Each shell of 12 vectors splits into two sets of 6 vectors related by a mirror. The two sets have different hoppings, which breaks the mirror symmetries. We find that the model reproduces the DFT band along $\Gamma$, M and K with an rms error of 0.04~meV [\cref{fig:app_models}(a)]. The hoppings are available in the code repository.

We generate the ensemble as for NbSe$_2$, with the same random factor for the two sets of a shell and with the onsite energy kept fixed. As a result, the bandwidth of the training Hamiltonians ranges from 12.3 to 14.8~meV between the 5th and 95th percentiles, roughly $\pm9\%$. In the two CDW enantiomers the star-of-David lattice is rotated by $+13.9^\circ$ or $-13.9^\circ$ relative to the Ta lattice. We include both by mirroring $k_x\to-k_x$ for half of the energies. We rotate all images by $16.1^\circ$ so that a CDW peak is located along $q_x$, as in the measured maps after preprocessing. We compute the target, \cref{eq:target}, on a $64\times64$ grid covering $\pm0.36$~\AA$^{-1}$.

\subsection{QPI simulation, data sets and preprocessing}
\label[appendix]{app:qpi}

For the square lattice and TaSe$_2$ we solve the impurity problem exactly on the periodic $64\times64$ lattice,
\begin{equation}
\delta\rho(\mathbf{r},E)=-\frac{1}{\pi}\operatorname{Im}\operatorname{Tr}\sum_{ab}G_0(\mathbf{r}-\mathbf{R}_a,E)\,T_{ab}\,G_0(\mathbf{R}_b-\mathbf{r},E),
\end{equation}
where $\mathbf{R}_a$ are the impurity sites with potentials $V_a$. The $T$-matrix $T=(1-VG_0^{\mathrm{imp}})^{-1}V$, with $V=\operatorname{diag}(V_a)$ and $G^{\mathrm{imp}}_{0,ab}=G_0(\mathbf{R}_a-\mathbf{R}_b,E)$, accounts for all the multiple scattering processes, as given by the Lippmann--Schwinger equation $T=V+VG_0^{\mathrm{imp}}T$. For the pristine Green's function we use
\begin{equation}
G_0(\mathbf{r},E)=\int_{\mathrm{BZ}}\frac{d^2\mathbf{k}}{\Omega_{\mathrm{BZ}}}\,e^{i\mathbf{k}\cdot\mathbf{r}}\left[E+i\eta-H(\mathbf{k})\right]^{-1},
\end{equation}
with $\Omega_{\mathrm{BZ}}$ the area of the Brillouin zone and $\eta$ the LDOS broadening. Here $G_0$ and $T_{ab}$ are matrices in the internal degrees of freedom of the Bloch Hamiltonian $H(\mathbf{k})$, over which the trace runs, and they reduce to numbers for our single-orbital models. We evaluate the integral on the $k$-mesh of the periodic lattice. For NbSe$_2$ we use the same $T$-matrix with the Green's function of the CDW model on a periodic lattice of $90\times90$ Nb sites, that is $30\times30$ CDW supercells, since the lattice has to contain an integer number of $3\times3$ supercells. Its QPI is the Fourier amplitude of the total LDOS, and therefore it also contains the CDW and Bragg peaks. We mask these peaks afterwards. For a single configuration of 10 impurities, the QPI is dominated by the interference between the impurities, with fluctuations as large as the averaged signal. Therefore, we average all maps over $N_{\mathrm{r}}=100$ configurations,
\begin{equation}
c(\mathbf{q}) =
\frac{1}{N_{\mathrm{r}}}\sum_{n=1}^{N_{\mathrm{r}}}
\left|\sum_{\mathbf{r}}e^{-i\mathbf{q}\cdot\mathbf{r}}\left[\rho^{(n)}(\mathbf{r},E)-\bar\rho^{(n)}(E)\right]\right|,
\end{equation}
where $\bar\rho^{(n)}(E)$ is the spatial mean of the LDOS, whose subtraction cancels the $\mathbf{q}=0$ peak. The images that we give to the network, QPI and Fermi surface, have $64\times64$ pixels in all three systems and cover the full Brillouin zone for the square lattice. For NbSe$_2$ and TaSe$_2$ we interpolate the QPI from the reciprocal-lattice grid of the simulation onto a square window, $\pm0.9|\mathbf{G}|$ for NbSe$_2$ and for TaSe$_2$ the $\pm0.36$~\AA$^{-1}$ window of the target. This window lies inside the CDW Bragg peaks at 0.573~\AA$^{-1}$, and its corners extend beyond the first Brillouin zone and show replicas from the neighboring zones.

\label[appendix]{app:splits}%
We separate the datasets by Hamiltonian, with the two Hamiltonians of a square-lattice pair in the same set. The test Hamiltonians of the square lattice are surrounded by training Hamiltonians in the $(t',t'')$ plane [\cref{fig:app_models}(d)], and therefore the test set probes the interpolation within the family of band structures. Before training, we checked that the QPI maps of one Hamiltonian at neighboring energies have $\mathcal{F}<0.4$, with $\mathcal{F}=0.24$ for the square lattice and $\mathcal{F}=0.3$ for TaSe$_2$. For NbSe$_2$ we find $\mathcal{F}=0.56$, above this bound, due to the similar radial envelope that the tip imposes on all maps. Maps computed without the tip give $\mathcal{F}=0.32$. For the square lattice we also required that the mean $\mathcal{D}$ between a test Fermi surface and the closest training one exceeds 0.8, and we obtained 0.9. This check is the only place where the test set entered the design of the dataset, and we chose the network and the checkpoint with the validation set.

We take the logarithm of the target and rescale both images linearly to the range $-1$ to 1, separately for each image. During training, we blur the QPI with a Gaussian of width 0.35 to 0.9 pixels with probability 0.5, perturb it as $c\to c(1+0.05\,m)+0.05\,a$ with $m,a\sim\mathcal N(0,1)$ independently for each pixel, and normalize it again.

\section{Network and training}
\label[appendix]{app:network}

\begin{table}[htbp]
\caption{\label{tab:arch}Network and training settings, identical for all datasets.}
\begin{ruledtabular}
\begin{tabular}{ll}
Input/output size & $64\times64$, one channel \\
Context tokens & $16\times16=256$, dimension $d_{\mathrm{cond}}=64$ \\
U-Net channels & 128, 256, 512, 1024 \\
Blocks per level & 2, cross-attention at every level \\
Diffusion steps $T$ & 300 \\
$\beta$ schedule & linear, $10^{-3}$ to $5\times10^{-2}$ \\
Optimizer & Adam, learning rate $10^{-4}$ \\
Batch size, epochs & 10, 125 \\
Dropout, EMA & none \\
Condition dropout & 0.2 \\
Guidance scale $w$ & 3 \\
Checkpoint & lowest validation denoising loss \\
Hardware, time & one GPU, $\approx9$~h square lattice, \\
 & $\approx3.5$~h NbSe$_2$, $\approx2$~h TaSe$_2$ \\ \end{tabular}
\end{ruledtabular}
\end{table}

The denoiser is the conditional U-Net of the \texttt{diffusers} library, configured as in \cref{tab:arch}. The noisy Fermi surface passes through downsampling and upsampling paths, and the timestep is encoded and added to the residual blocks. The QPI encoder is a stack of convolutions, each followed by group normalization and a ReLU, in the sequence Conv(1,16), Conv(16,32), Down(32,32), Conv(32,32), Conv(32,32), Down(32,32), Conv(32,64). Here Conv$(a,b)$ is a $3\times3$ convolution from $a$ to $b$ channels and Down$(a,b)$ a $4\times4$ convolution with stride 2. The encoder reduces the $64\times64$ map to a $16\times16$ grid of 256 context tokens of dimension $d_{\mathrm{cond}}=64$, and the U-Net attends to these tokens at all four resolution levels. For classifier-free guidance~\cite{HoSalimans2022} we replace the condition by a null context, equal to zero, for 20\% of the training examples. In a prediction we combine the conditional and unconditional noise estimates with the guidance scale $w=3$. We chose this value in advance, and the results change little between $w=2$ and 5 (\cref{app:controls}).

\begin{figure}[t]
\includegraphics[width=\columnwidth]{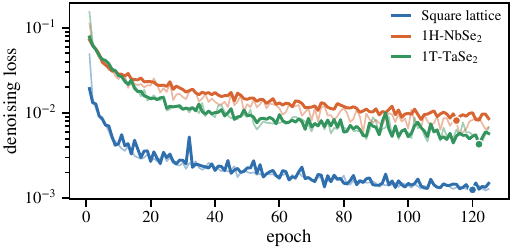}
\caption{\label{fig:app_training}\textbf{Training.} Denoising loss on the training set (thin lines) and on the validation set with fixed noise (thick lines). Dots mark the selected checkpoints at epochs 120 (square lattice), 115 (NbSe$_2$) and 122 (TaSe$_2$).}
\end{figure}

We train the algorithm on the three datasets in the same way, with the plain Adam update at a constant learning rate. After each epoch we evaluate the denoising loss on the validation set with fixed noise and keep the best epoch (\cref{fig:app_training}). We used the test sets only after this choice. We trained the algorithm once on each dataset, and therefore the spreads that we give are over the predictions and the test maps of one training run.

\section{Synthetic benchmark}
\label[appendix]{app:benchmark}

\subsection{Protocol, reference values and band position}

The IASSD compares the sets of the brightest pixels of two images. For an image $I$ we define
\begin{equation}
\mathcal{S}(I)=\{\mathbf{r}\mid I(\mathbf{r})\ge Q_p(I)\},
\end{equation}
where $Q_p(I)$ is an intensity percentile with $p$ fixed for all images, and where $\mathbf{r}$ is a position in the image. For the predicted set $A$ and the target set $B$, we define
\begin{equation}\label{eq:dsym}
\begin{split}
d_{\mathrm{sym}}(A,B)=
\frac{1}{|A|+|B|}
\Bigg[&
\sum_{\mathbf{a}\in A}\min_{\mathbf{b}\in B}\|\mathbf{a}-\mathbf{b}\|_2\\
&+
\sum_{\mathbf{b}\in B}\min_{\mathbf{a}\in A}\|\mathbf{b}-\mathbf{a}\|_2
\Bigg],
\end{split}
\end{equation}
which has the form of the average symmetric surface distance used in image segmentation~\cite{Heimann2009}. From it we define the inverse average symmetric surface distance
\begin{equation}
\mathcal{D}=\frac{1}{1+d_{\mathrm{sym}}},
\label{eq:iassd}
\end{equation}
so that $\mathcal{D}=1$ means exact overlap and smaller values mean a larger mismatch. We take the brightest 7.5\% of the pixels ($p=92.5$) and measure distances in pixels. We made this choice in advance, and we used the test sets only after selecting the checkpoint of each training run with its validation loss. For the QPI fidelity we use the Pearson coefficient~\cite{Pearson1895}
\begin{equation}
\mathcal{F}=\frac{\langle\delta c_{\mathrm{in}}\,\delta c_{\mathrm{sim}}\rangle}{\sqrt{\langle\delta c_{\mathrm{in}}^2\rangle\langle\delta c_{\mathrm{sim}}^2\rangle}},
\label{eq:pearson}
\end{equation}
where $\delta c(\mathbf{q})=c(\mathbf{q})-\bar c$ is the deviation of a map from its mean $\bar c$ and $\langle\cdots\rangle$ is the average over the pixels $\mathbf{q}$ of the two maps. We use the same definition for $\mathcal{F}$ between any two maps, also of Fermi surfaces or of radial profiles.

For each dataset and each $\sigma\in\{0,0.05,0.1,5\}$ we generate 300 Fermi surfaces for QPI maps of the test set, with independent noise for each prediction. For the square lattice, we generate one Fermi surface for each of the 600 test maps at $\sigma=0$ and for 300 of them at the other values of $\sigma$, and we compute $\mathcal{D}$ with the nearer of the two compatible Fermi surfaces (\cref{app:baselines}). We normalize the test QPI, perturb it as $c\to c(1+\sigma m)+\sigma a$ and normalize it again. At $\sigma=5$ the QPI map is essentially pure noise.

In \cref{fig:bench_square,fig:bench_nbse2,fig:bench_tase2} we show $\mathcal{D}$ for single predictions (points) with the mean (line) and the 5th to 95th percentile range (shading), and $\mathcal{F}$ for one prediction per test map (points) with the median (line). The solid and dotted gray lines are the median $\mathcal{F}$ of the true Hamiltonian re-simulated and of different test maps. In panel (a) the target shown and $\mathcal{D}$ are those of the compatible Fermi surface nearer to the prediction. In panel (e) we show $\mathcal{F}$ at $\sigma=0$ for the test maps and as their median in groups along the energy. The gray band is the interquartile range (IQR) of $\mathcal{F}$ for a cut chosen at random, between each test QPI and the other maps of the dataset, with the median dotted. In panel (f) the selected cut is the energy of the member of the set matched to the prediction (\cref{app:forward}), the dashed line marks equality, and $|\Delta E|$ is the distance between the selected and the true energy. For the square lattice the two compatible Fermi surfaces of a map belong to opposite energies, which leaves the sign undetermined. Therefore, we compare the absolute values of the energies (\cref{app:baselines}).

We use three reference values computed on the test targets. The random-pair value is the mean $\mathcal{D}$ between two different targets. The mean-surface reference is $\mathcal{D}$ between each target and the pixel-wise mean of the log-scaled training Fermi surfaces. The one-pixel reference is $\mathcal{D}$ between each target and itself shifted by one pixel. For the square lattice the three values are 0.236, 0.192 and 0.796, excluding the pairs of a target with itself or with its partner. For NbSe$_2$ they are 0.287, 0.313 and 0.65, and for TaSe$_2$ 0.237, 0.22 and 0.633. Since a shift of one pixel strongly reduces the overlap of thin contours, a prediction accurate within one pixel can exceed this reference.

\begin{figure*}[t]
\includegraphics[width=\textwidth]{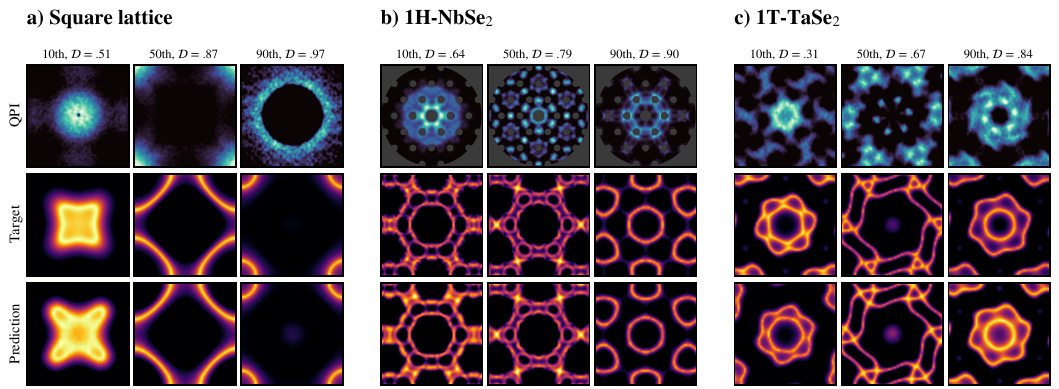}
\caption{\label{fig:app_examples}\textbf{Test predictions at fixed percentiles of $\mathcal{D}$} ($\sigma=0$). For each system the columns are the predictions at the 10th, 50th and 90th percentile of the 300 predictions\ (600 for the square lattice, where the target shown is the compatible Fermi surface nearer to the prediction). Rows show the QPI map, the target and the prediction.}
\end{figure*}

We find that the IASSD depends on the position of the cut in the band (\cref{tab:band}). In \cref{fig:app_examples} we show predictions at fixed percentiles of $\mathcal{D}$.

\begin{table}[htbp]
\caption{\label{tab:band}Values of $\mathcal{D}$ by band position ($\sigma=0$, mean over the predictions of each test map). Mid-band denotes a filling $\nu$ with $|\nu-0.5|<0.15$, and band edges denote $|\nu-0.5|>0.35$. The random-pair value is taken over pairs within the subset.\ For NbSe$_2$ $n$ counts the maps, two for each Fermi surface.}
\begin{ruledtabular}
\begin{tabular}{llrrrr}
 & Subset & $n$ & Random pair & Algorithm & One pixel \\
\hline
Square & band edges & 176 & 0.505 & 0.831 & 0.867 \\
 & mid-band & 188 & 0.338 & 0.793 & 0.751 \\
 & all & 600 & 0.236 & 0.804 & 0.796 \\
NbSe$_2$ & band edges & 58 & 0.332 & 0.644 & 0.722 \\
 & mid-band & 82 & 0.497 & 0.797 & 0.615 \\
 & all & 240 & 0.287 & 0.747 & 0.650 \\
TaSe$_2$ & band edges & 28 & 0.279 & 0.602 & 0.670 \\
 & mid-band & 37 & 0.367 & 0.551 & 0.624 \\
 & all & 120 & 0.237 & 0.590 & 0.633 \\
\end{tabular}
\end{ruledtabular}
\end{table}

\subsection{Guidance and shuffled QPI}
\label[appendix]{app:controls}

To check that the algorithm uses the QPI, we generate new Fermi surfaces for 300 of the square-lattice test maps ($\sigma=0$, the same 300 as for $\sigma>0$) under 7 conditions with the same noise. These are the matched QPI at guidance $w=0$, 1, 2, 3, 5 and 8 and the QPI of a different Hamiltonian, excluding the partner, at $w=3$. Since the null context is zero, $w=0$ corresponds to the algorithm without QPI.

\begin{figure}[t]
\includegraphics[width=\columnwidth]{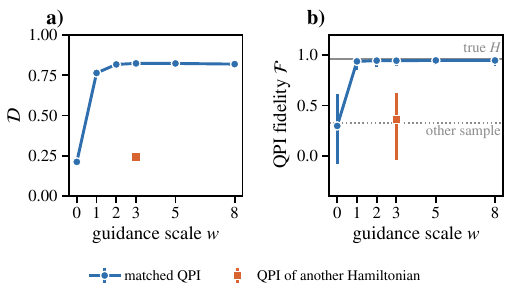}
\caption{\label{fig:app_controls}\textbf{Guidance and shuffled QPI} (square lattice, $\sigma=0$). \textbf{(a)} $\mathcal{D}$, mean and standard error. \textbf{(b)} QPI fidelity $\mathcal{F}$, median and interquartile range, with the median $\mathcal{F}$ of the true Hamiltonian re-simulated (solid gray) and of different test maps (dotted gray). Blue is the matched QPI versus the guidance scale $w$, where $w=0$ means no QPI. Orange is the QPI of another Hamiltonian at $w=3$, compared with the target (a) or the QPI (b) of the test map itself.}
\end{figure}

Without the QPI, we find that the mean $\mathcal{D}$ drops to 0.21, below the random-pair value. With the matched QPI at $w=3$ it is 0.82, in agreement with \cref{fig:bench_square}(c). With the QPI of another Hamiltonian, the prediction follows the QPI map it is given ($\mathcal{D}=0.82$, as for the matched map), whereas its $\mathcal{D}$ with the target of the test map is 0.24 [\cref{fig:app_controls}(a)]. With the QPI fidelity we obtain the same picture [\cref{fig:app_controls}(b)]. Without the QPI the median $\mathcal{F}$ is 0.3, close to the value of 0.32 between different test maps. With the matched QPI at $w=3$ it is 0.95. With the QPI of another Hamiltonian the re-simulated QPI reproduces the QPI the algorithm was given ($\mathcal{F}=0.95$), whereas its $\mathcal{F}$ with the QPI of the test map itself is low (0.36, close to the value between different test maps). Therefore, we conclude that the algorithm follows the QPI map it is given. Both the IASSD and the QPI fidelity are nearly constant between $w=2$ and 8, and they are lower at $w=1$ ($\mathcal{D}=0.76$ and $\mathcal{F}=0.94$). The value $w=3$, which we chose in advance, is on this plateau.

\subsection{QPI fidelity}
\label[appendix]{app:forward}

We match each predicted Fermi-surface map to one member of a set of model Fermi surfaces, where a member is a Hamiltonian at one energy. Among the members that correlate best with the prediction, we take the one with the highest $\mathcal{D}$. The set of each system covers the hoppings of its training ensemble and the energies of its band, and for TaSe$_2$ both enantiomers. We simulate the QPI of the matched member with the same simulation as in training and new impurity configurations, and we compute $\mathcal{F}$ of \cref{eq:pearson} with the original QPI map, over the unmasked pixels for NbSe$_2$ (\cref{app:nbse2}). For NbSe$_2$ the re-simulated QPI includes the tip at the height of the test map. As references we use the member matched to the true target, the true Hamiltonian re-simulated with new impurities and the QPI of the other test maps. The size of each set and the values of $\mathcal{F}$ for each system are given in the code repository~\cite{code}. On the NbSe$_2$ test set 12 of the 240 maps, all at the bottom of the band, are assigned to a cut at the top of the band [\cref{fig:bench_nbse2}(f)]. Seen through the tip, the QPI of the small electron pockets at the bottom of the band and that of the hole pocket at the top are both dominated by a small ring around $\mathbf{q}=0$. Several of these maps are computed with the tip close to the layer, where the training set contains few such maps at the bottom of the band. When we retrain with more maps per Hamiltonian, including one close to the layer, these failures become rarer. However, the retrained algorithm exceeds the random cuts of \cref{sec:experiment} at fewer measured biases. Therefore, we keep the algorithm trained with two maps per Hamiltonian.

The true Hamiltonian re-simulated yields $\mathcal{F}$ close to 1, where the deviation stems from the different impurity configurations. The member matched to the true target is nearly as good, which shows that the sets are sufficiently dense. For NbSe$_2$ the tip imposes a similar radial envelope on all maps, so that $\mathcal{F}$ between different test maps is already well above zero. When we subtract the radial profile of each map, it vanishes, whereas the predictions and the true Hamiltonian keep a high $\mathcal{F}$. When the QPI map is pure noise ($\sigma=5$), the QPI fidelity falls to the value between unrelated maps in all three systems, for NbSe$_2$ once the radial profile is subtracted. Therefore, the QPI fidelity measures how much the predictions use the QPI. For TaSe$_2$ we find that a low QPI fidelity largely coincides with a low IASSD, whereas for the square lattice and NbSe$_2$ the two are only weakly related. The matched member also provides the energy of the cut. Its median distance from the true energy is about 1.5\% of the bandwidth for the two materials and 2\% for the square lattice, where we take the distance between the absolute values of the energies. This is roughly 10 to 15 times smaller than the distance to the energy of another test map. For the square lattice the matched member can have hoppings different from those of the true Hamiltonian, since nearly the same contour appears for different Hamiltonians at different energies.

\subsection{Degeneracy and deterministic reference networks}
\label[appendix]{app:baselines}
\begin{figure*}[t]
\includegraphics[width=\textwidth]{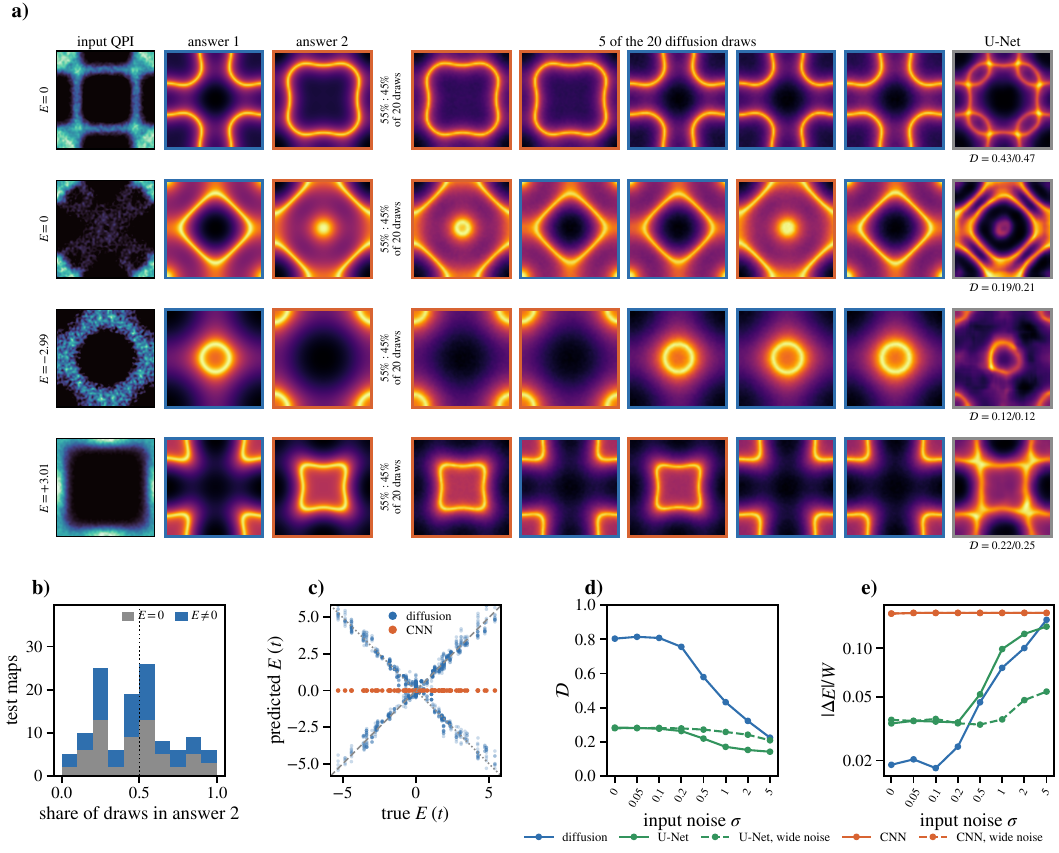}
\caption{\label{fig:app_baselines}\textbf{Degeneracy and deterministic reference networks on the square lattice.} \textbf{(a)} Four test maps with their two compatible Fermi surfaces (blue and orange), predictions of the diffusion model framed by the solution they reproduce, and the U-Net output. \textbf{(b)} Share of the predictions that return the second solution. \textbf{(c)} Energy selected by the diffusion model and energy returned by the CNN against the true energy. \textbf{(d)} Mean $\mathcal{D}$ and \textbf{(e)} energy error versus the noise $\sigma$ added to the QPI map.}
\end{figure*}
{
We now show that the square-lattice family has an exact degeneracy. The transformation $\hat{c}_{\mathbf{r}}\to e^{i\mathbf{Q}\cdot\mathbf{r}}\hat{c}_{\mathbf{r}}$ with $\mathbf{Q}=(\pi,\pi)$ changes the sign of the nearest-neighbor hopping $t$, leaves $t'$ and $t''$ unchanged and shifts the momenta by $(\pi,\pi)$. Together with a change of sign of the whole Hamiltonian it yields, for the dispersion of the Hamiltonian of \cref{eq:cuprate_H} with $\mu=0$,
\begin{equation}
\varepsilon_{-t',-t''}(\mathbf{k})=-\varepsilon_{t',t''}\left(\mathbf{k}+(\pi,\pi)\right).
\label{eq:partner}
\end{equation}
The contour of the Hamiltonian $(-t',-t'')$ at the energy $-E$ is therefore that of $(t',t'')$ at $E$ shifted by $(\pi,\pi)$. The transformation is diagonal in the sites and preserves the LDOS. With impurity potentials $V$ the LDOS of $(-t',-t'')$ at $-E$ then equals that of $(t',t'')$ at $E$ with the potentials $-V$. Since the potentials are taken from a distribution that is symmetric around zero, the QPI maps of the two have the same distribution. As a result, each QPI map of the family has two compatible Fermi surfaces, and the energy of its cut is determined only up to its sign. In the dataset we include both members of each pair (\cref{app:data}).

To test how the algorithm treats this degeneracy, we take 120 test maps, for each of the 60 test pairs one Hamiltonian at $E=0$ and at one other energy, and generate 20 Fermi surfaces for each (\cref{fig:app_baselines}). We find that each prediction reproduces one of the two compatible Fermi surfaces, with a median $\mathcal{D}$ of 0.88 to the nearer one. The second solution is obtained in 46\% of the predictions. For 93\% of the maps each of the two solutions receives between 10\% and 90\% of the predictions [\cref{fig:app_baselines}(b)]. The energy of the selected cut follows $E$ or $-E$ accordingly [\cref{fig:app_baselines}(c)].

We compare the algorithm with two deterministic networks trained on the same 2400 pairs with a mean-squared-error loss. The first is a U-Net with four resolution levels and 32, 64, 128 and 256 channels (1.9 million parameters), which maps the QPI to the Fermi-surface map. The second is a convolutional network (CNN) with the same four levels (1.7 million parameters), which maps the QPI to the energy of the cut. We train both with Adam at a learning rate of $10^{-3}$ in batches of 16 for 100 epochs and keep the epoch with the lowest validation loss. We train each of them twice, once with the input perturbation of the diffusion model (\cref{app:splits}) and once with a wider noise, where for half of the QPI maps the strength of the perturbation is chosen uniformly between 0 and 2. Both networks receive the same QPI maps as the diffusion model. We obtain the energy of a U-Net output from its matched member of the set, as for the predictions of the diffusion model (\cref{app:forward}).

We find that the U-Net returns the average of the two compatible Fermi surfaces [\cref{fig:app_baselines}(a)]. On the 120 maps its output has a fidelity $\mathcal{F}=0.98$ with the mean of the two compatible Fermi-surface maps and $\mathcal{F}=0.71$ with the nearer of the two (medians). Its median $\mathcal{D}$ to the nearer one is 0.32, as for the mean map itself (0.31). On the whole test set its mean $\mathcal{D}$ is 0.28 at $\sigma=0$ against 0.8 for the diffusion model, and it remains below that of the diffusion model at all noise levels and for both trainings [\cref{fig:app_baselines}(d)]. The CNN returns zero for all maps, the mean of $E$ and $-E$, which leads to an error of $0.17\,W$ [\cref{fig:app_baselines}(c,e)]. The energy obtained from the U-Net output is more accurate, since the average still contains the contour. Its absolute value is within $0.034\,W$ of the true one at $\sigma=0$, against $0.019\,W$ for the diffusion model. For strong noise on the QPI map, the diffusion model, which was trained only with a perturbation of strength 0.05, loses this advantage in the energy. At $\sigma=1$ its error is $0.076\,W$ against $0.036\,W$ for the U-Net trained with the wide noise [\cref{fig:app_baselines}(e)].

The four maps of \cref{fig:app_baselines}(a), two at $E=0$ and two at other energies, are those with a share of predictions in the second solution closest to the median. For each map we show 5 of the 20 predictions of the diffusion model, in the proportion given on the left, and the output of the U-Net trained with the perturbation of the diffusion model, with its $\mathcal{D}$ to the two solutions. Panels (b) and (c) show the 120 maps, and in (c) the dashed and dotted lines are $E$ and $-E$. Panels (d) and (e) show the whole test set, with $\mathcal{D}$ to the nearer compatible Fermi surface and the median distance between the absolute values of the predicted and true energies in units of $W$. The dashed lines in (d,e) are the networks trained with the wide noise.
}

\section{Measurements and experimental inference}
\label[appendix]{app:experiment}
\begin{figure*}[t]
\includegraphics[width=\textwidth]{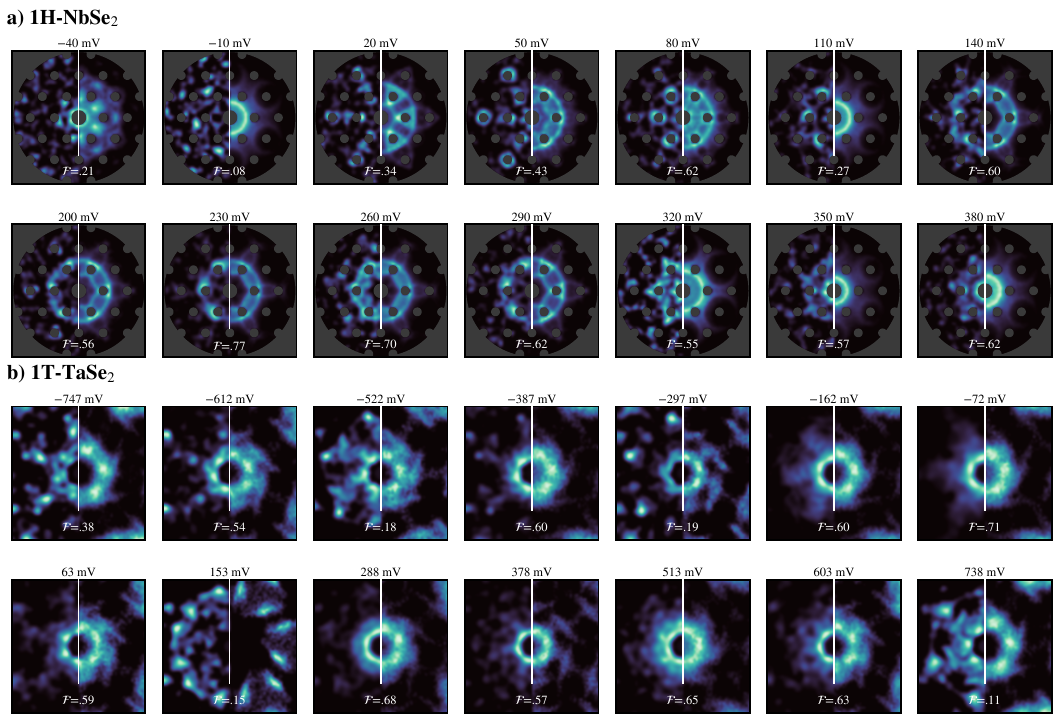}
\caption{\label{fig:app_experiment}\textbf{Measured QPI maps at 14 biases of each grid.} The biases are spread evenly over the measured range. Each map is split at $q_x=0$ with the cleaned measured map on the left and the QPI re-simulated from the prediction with the median $\mathcal{F}$ on the right. \textbf{(a)} 1H-NbSe$_2$ with the masked pixels in gray, re-simulated through the tip at 4~\AA. \textbf{(b)} Monolayer 1T-TaSe$_2$ with the chiral model.}
\end{figure*}

\subsection{Samples and spectroscopic grids}

Both samples are monolayers grown by molecular beam epitaxy on HOPG, following Ref.~\cite{Ganguli2022} for 1H-NbSe$_2$ and Ref.~\cite{Wang2025} for 1T-TaSe$_2$. At each point of a spectroscopic grid we stabilize the tip at the setpoint, open the feedback loop and record \dIdV{} with a lock-in amplifier while sweeping the sample bias $V$. Therefore, a positive bias probes the empty states, which is the convention of $E=eV+\delta$ in \cref{sec:inverse}.

The 1H-NbSe$_2$ grid consists of $220\times220$ spectra over $20\times20$~nm$^2$ and was measured at 4~K. The setpoint is 400~mV and 400~pA, the bias goes from 400 to $-50$~mV in steps of 10~mV and the lock-in modulation is 5~mV. The 1T-TaSe$_2$ grid consists of $122\times122$ spectra over $35\times35$~nm$^2$ and was measured at 5~K. The setpoint is 750~mV and 0.42~nA, the bias goes from 750 to $-750$~mV in steps of 3~mV and the lock-in modulation is 10~mV.

\subsection{From the grids to the QPI maps}

We process each \dIdV{} map of the two grids in the same way. We crop it to a region without tip changes, subtract the background, taper the defects and take the Fourier amplitude. We then correct drift and calibration errors with a linear transformation that brings 6 reference peaks onto a perfect hexagon and bring the map to the frame of the training data. The reference peaks are the atomic Bragg peaks for NbSe$_2$ and the $\sqrt{13}$ CDW peaks for 1T-TaSe$_2$, whose grid is too coarse to resolve the Bragg peaks.

The essential step is to remove the peaks that the simulated maps do not contain. For NbSe$_2$ these are the CDW and Bragg peaks, which we mask as in training. For 1T-TaSe$_2$ they are a few non-dispersing peaks, the $\mathbf{q}=0$ peak and a streak left by a tip change. Since single maps are noisy, we build each QPI map as the average of three neighboring biases, smooth it slightly and symmetrize it under $C_6$. This leads to 15 maps between $-40$ and 380~mV for NbSe$_2$ and 34 maps between $-747$ and 738~mV for 1T-TaSe$_2$.

\subsection{Inference on the measured maps}

For each map we generate 200 Fermi surfaces and compute $\mathcal{F}$ of \cref{app:forward} for 10 of them (\cref{fig:app_experiment}). We re-simulate the NbSe$_2$ maps with the tip at 4~\AA\ for the whole grid, the height that gives the highest median $\mathcal{F}$. As a reference we take a cut chosen at random, given by $\mathcal{F}$ between the measured map and each simulated map of the dataset. At several biases $\mathcal{F}$ comes close to that of the best simulated map of the dataset, whereas at $-10$ and 110~mV it is below the median of the random cuts.

In \cref{fig:experiment}(b,c) we show the median and the 10th to 90th percentile range of the predictions of each map, 10 for $\mathcal{F}$ and 200 for the selected cut, which is measured from half filling of the model band. The gray bands are interquartile ranges, at the top for the simulated test set and below for the random cut. The triangles in (b) are located at the biases of (a), where the gold frame marks the best one.

As a check independent of the algorithm, we also compute $\mathcal{F}$ between each measured NbSe$_2$ map and the QPI of the unperturbed band at a range of energies. At the lowest positive biases the highest $\mathcal{F}$ is found in the same part of the band as the selected cut and changes little over more than 150~meV. Between energies 60~meV apart the contour of the band moves less than one pixel. The small rings around the masked CDW peaks stem from the tails of these peaks just outside the masked discs, since they disappear when the discs are widened. Between 20 and 80~mV we observe no feature around the K points, where the scattering between the pockets at $\Gamma$ and K would appear, in agreement with a tip that mostly probes the pocket at $\Gamma$.

In the space of the first principal components of the training QPIs, the median measured map of both grids is farther from its nearest training map than nearly all training maps are from theirs. Therefore, the measured maps are outside the simulated ensemble.

\section{\texorpdfstring{Measured 1T-TaSe$_2$}{Measured 1T-TaSe2}}
\label[appendix]{app:tase2_experiment}

We also applied the algorithm trained on 1T-TaSe$_2$ to a spectroscopic grid of the monolayer, with the 34 maps between $-747$ and 738~mV described in \cref{app:experiment} (\cref{fig:app_tase2_experiment}). From the QPI fidelity alone, the result appears as good as for NbSe$_2$. The re-simulated QPI has $\mathcal{F}$ above 0.4 at 24 of the 34 biases, with a median of 0.55 and a maximum of 0.69 at 18~mV. At 153 and 198~mV and above 600~mV, where the measured maps change qualitatively, $\mathcal{F}$ is low, and it is below 0.2 at three negative biases. In \cref{fig:app_tase2_experiment}(a) to (d) the panels are as in \cref{fig:experiment}, with $\mathcal{F}$ and the selected cut from the same 10 predictions of each map and the dashed line $E=eV$ in (d). The spectrum of (b) is normalized to its maximum, and the shaded gap is where \dIdV{} is below twice its value at zero bias.

We now show with four observations that this agreement stems from the radial profile of the maps, and that the electronic structure of the monolayer is beyond the single-particle training data. First, the biases where the agreement is best lie inside the gap of the sample. The \dIdV{} spectrum averaged over the grid [\cref{fig:app_tase2_experiment}(b)] has a gap between about $-150$ and 100~mV, with a strong peak at $-340$~mV below it and a weaker one at 180~mV above it. We attribute the weaker peak to the upper Hubbard band of the star-of-David band and the upper end of the strong peak to the lower one~\cite{Chen2020,Nakata2021}. In contrast, the model has a metallic band 14~meV wide at the Fermi level. The 5 maps inside the gap have $\mathcal{F}$ between 0.56 and 0.69, among the highest of the grid, while at the weaker peak the QPI fidelity is low ($\mathcal{F}=0.15$ and 0.03 at 153 and 198~mV). Here, a cut chosen at random already yields a high $\mathcal{F}$. For the 24 maps with $\mathcal{F}>0.4$, the best of the 720 simulated maps of the dataset reaches $\mathcal{F}=0.5$ to 0.77, since many contours of the model give rise to a ring. At 15 of the 34 biases $\mathcal{F}$ exceeds the 95th percentile of the random cuts [\cref{fig:app_tase2_experiment}(c)]. Second, the selected cut is the same at all biases [\cref{fig:app_tase2_experiment}(d)]. Where $\mathcal{F}>0.4$ the energy of the matched model remains between 0.9 and 2.3~meV, a tenth of the bandwidth, while the bias changes by more than a volt. Third, we find that the agreement stems from the radial profile, whereas the shapes of the contours differ. The radial profiles of the measured and re-simulated maps have a fidelity $\mathcal{F}=0.89$. With the radial profiles subtracted, the maps have $\mathcal{F}=0.05$ (medians over the 24 biases). Much of the QPI fidelity stems from a bright ring at small $q$ that is present at all biases. Fourth, the model band is narrower than the energy resolution of the measurement. The band is 14~meV wide, each map averages 9~mV and the broadening of the monolayer on its substrate is typically 10 to 40~meV, whereas the simulated maps have a full width of $2\eta=2$~meV. The algorithm was trained with a broadening much smaller than that of the measurement, which is also the reason for its good performance on simulated data.\ Simulated maps at a larger broadening show this directly, since from about 8~meV even the true band no longer determines the energy of the cut [\cref{fig:app_tase2_experiment}(f) to (i)].

In \cref{fig:app_tase2_experiment}(f) to (i) we simulate the test maps again with a larger LDOS broadening $\eta$, which averages the LDOS over energy, and we use the algorithm trained at $\eta=1$~meV. The map of \cref{fig:app_tase2_experiment}(f) is at $E=1.8$~meV, in the upper half of a band of width $W=14.3$~meV, at $\eta$ from 1 to 20~meV. In \cref{fig:app_tase2_experiment}(g) we show the mean $\mathcal{D}$ over the test set at each $\eta$ with the 5th to 95th percentile range, and the dotted line corresponds to two different targets. In \cref{fig:app_tase2_experiment}(h) we show the median distance between the selected cut and the true energy in units of $W$, for the algorithm and for a reference with the true band. This reference takes the energy at which QPI simulated with the true band at the same $\eta$ has the highest $\mathcal{F}$ with the QPI map. The dotted line corresponds to a random cut. In \cref{fig:app_tase2_experiment}(i) we show $\mathcal{F}$ of one prediction per test map as the median and the interquartile range, with the median $\mathcal{F}$ of the true Hamiltonian re-simulated (solid) and of another test map (dotted). The dashed line in (g) to (i) marks the median bandwidth.

As for NbSe$_2$, the measured maps are outside the simulated ensemble (\cref{app:experiment}). With this example we show that a high QPI fidelity reflects the electronic structure of the sample when the model used to simulate the QPI describes the physics of the measured system. For this monolayer the training data require electronic correlations, since it is a Mott insulator~\cite{Chen2020,Nakata2021,Tian2024}, whereas the single-particle model describes a metal.

\bibliography{ref}

\end{document}